\documentclass[12pt]{article}
\usepackage[english]{babel}
\usepackage[dvipsnames,svgnames]{xcolor}
\usepackage{graphicx}
\usepackage[authoryear,round]{natbib}
\usepackage{booktabs}
\usepackage[margin=20mm]{geometry}
\usepackage{hyperref}
\hypersetup{
    colorlinks = true,
    linkcolor = blue,
    anchorcolor = blue,
    citecolor = blue,
    filecolor = blue,
    urlcolor = blue,
	pdfauthor={Luigi Foschini},
	pdftitle={Wind or jet? X-ray absorption in 1H 0323+342 in relation to a possible neutrino flare}
    }
\usepackage{amssymb,amsmath}
\usepackage{url}

\newcommand{\src}{\texorpdfstring{1H\,0323+342}{1H 0323+342}}
\newcommand{\Fermi}{\textit{Fermi}}
\newcommand{\phflux}{ph\,cm$^{-2}$\,s$^{-1}$}

\begin{document}

\title{Wind or jet? X-ray absorption in 1H 0323+342\\in relation to a possible neutrino flare}
\author{Luigi Foschini\\
\small{Brera Astronomical Observatory}\\
\small{National Institute of Astrophysics (INAF)}\\
\small{Milano/Merate, Italy}\\
\small{email: \texttt{luigi.foschini@inaf.it}}
}
\date{December 21, 2026}
\maketitle

\begin{abstract}
On 2015 October~31, \emph{IceCube} detected two neutrino events within 106~s from the direction of the
jetted narrow-line Seyfert~1 galaxy 1H~0323+342, during $\gamma$-ray activity and X-ray absorption. I
reanalysed the \textit{Swift} and \textit{Fermi}-LAT data of that period and the public \emph{IceCube} data,
and compared them with the $\gamma$-ray outburst of 2025 September, when no neutrinos were detected.
An absorption edge at a rest-frame energy of $1.06\pm0.05$~keV, with optical depth 0.6--1.0, is
required at $\geq99\%$ confidence on October~22 and 31; its depth follows the soft X-ray flux of the
corona, which varies together with the ultraviolet emission of the disc
($L_{\rm disc}\simeq7\times10^{44}$~erg~s$^{-1}$). The $\gamma$-ray flux peaked one day before the
neutrinos, at 14 times the catalogue average. The doublet is not significant, and only the more
energetic event is plausibly astrophysical. An outflow producing the edge would lack, by a factor of
about five, the power needed for the neutrino, but could be the target of the protons of the jet if
its column is $10^{23}$--$10^{24}$~cm$^{-2}$. In 2025 the jet was brighter, whereas the absorber was
weaker or absent. In the public \emph{IceCube} data of 2011--2018, no other $\gamma$-ray outburst or X-ray
edge coincides with a high-energy event, and a neutrino rate proportional to the $\gamma$-ray flux is
disfavoured. The chance probability of the coincidence is $3\times10^{-4}$ ($\simeq3.5\sigma$) for
thresholds set by the observed event, and $\sim0.1$--0.2 after trials over the other variable
$\gamma$-ray AGN, for the same thresholds. If the neutrino is
astrophysical, the only scenario consistent with the available data is the interaction of protons
accelerated in the jet with the absorber crossing it, during the rare states in which both are
present.
\end{abstract}

\section{Introduction}
\label{sec:intro}

1H~0323+342 (also known as B2~0321+33 and 2MASX~J0324+3410) is a peculiar type of jetted active galactic nucleus (AGN). \citet{ZHOU2007} classified it as a narrow-line Seyfert 1 galaxy (NLS1) at $z=0.063$ with a relativistic jet. Its optical spectrum meets the NLS1 criteria, with FWHM(H$\beta$)~$\simeq1600$~km~s$^{-1}$, [O\,\textsc{iii}]/H$\beta\simeq0.12$, and prominent Fe\,\textsc{ii} emission, whereas at radio frequencies the source has a flat spectrum above 1~GHz and, at 8.4~GHz, a compact core with a one-sided jet on milliarcsecond scales. Its flux is strongly variable in the radio, optical and X-ray bands. On \textit{Hubble Space Telescope} images, the host galaxy shows an apparent one-armed spiral extending to about 16~kpc, with the nucleus displaced from the centre of the galaxy \citep{ZHOU2007}. In the current terminology, 1H~0323+342 is a jetted NLS1.

A few years earlier, \citet{FALCONE2004} had included the source, under the name B2~0321+33, in a search for TeV emission from high-peaked flat-spectrum radio quasars carried out with the Whipple 10-m imaging Cherenkov telescope. At that time, the source had not yet been recognised as an NLS1, and its soft X-ray emission, due to the accretion disc, was probably mistaken for the high-frequency peak of the synchrotron emission \citep{FOSCHINI2012}. No steady emission was detected in the seasons 2001/2002 and 2002/2003, with a 95\% upper limit of 0.10 Crab units at energies above $\sim400$~GeV. On 2001 October 22, however, the flux rose to $0.46\pm0.14$ Crab units, an excess with a pre-trial significance of $3.3\sigma$, reduced to $2.5\sigma$ after accounting for the number of nights examined. \citet{FALCONE2004}
regarded it as marginal evidence of a flare, which could be explained by a statistical fluctuation; \citet{ZHOU2007} nevertheless listed this possible TeV detection among the blazar-like properties of the source.

The host galaxy was later studied by \citet{ANTON2008}, who analysed $B$ and $R$ images obtained with the Nordic Optical Telescope. They found a ring-like structure, and the $B-R$ colour image revealed two bluish regions: one coincident with the nucleus, attributed to the AGN, and an extended one within the ring, which they interpreted as possible thermal emission from a burst of star formation triggered by an interaction or merger with another galaxy. The merger scenario was later supported by the optical and near-infrared imaging of \citet{LEONTAVARES2014}.

The \textit{Fermi} Large Area Telescope (LAT) then detected $\gamma$ rays from 1H~0323+342, which was one of the three radio-loud NLS1s, together with PKS~1502+036 and PKS~2004$-$447, reported by \citet{LAT2009}. After the first detection of an NLS1 at high energies, PMN~J0948+0022 \citep{LAT2009A}, these discoveries suggested that $\gamma$-ray NLS1s form a new class of AGN with relativistic jets, in addition to blazars and radio galaxies \citep[for reviews, see][]{FOSCHINI2012,FOSCHINI2020}.

Since then, 1H~0323+342 has been studied extensively at all wavelengths. The mass of the central black hole has been estimated with several methods. Reverberation mapping of the H$\beta$ and Fe\,\textsc{ii} lines, with time lags of about 15 days, gives $3.4^{+0.9}_{-0.6}\times10^{7}\,M_{\odot}$ \citep{WANG2016}, in agreement with single-epoch virial estimates and with fits of the accretion disc emission, which are in the range $\sim1$--$4\times10^{7}\,M_{\odot}$ \citep{ZHOU2007,LAT2009,FOSCHINI2015,LANDT2017}. The relation between black hole mass and bulge luminosity and the X-ray variability give values about
one order of magnitude higher and lower, respectively ($1.6$--$4.0\times10^{8}\,M_{\odot}$, \citealp{LEONTAVARES2014};
$2.8$--$7.9\times10^{6}\,M_{\odot}$, \citealp{PAN2018}), likely because of
the contamination by the jet \citep{FOSCHINI2020}. The optical and
ultraviolet emission is dominated by the accretion disc in all activity
states \citep{ITOH2014,PALIYA2014}. 

VLBI observations show a compact core with a
one-sided jet on parsec scales \citep{WAJIMA2014,FUHRMANN2016}, with
superluminal apparent speeds of $\sim9c$ \citep{LISTER2016,LISTER2019}. At
about 7~mas from the core ($\sim8$~pc in projection), the jet changes its
shape from parabolic to conical, and a quasi-stationary feature, interpreted
as a recollimation shock, is observed \citep{DOI2018,HADA2018}. A similar
transition is known in M87 \citep{ASADA2012} and was later found in other
nearby AGN \citep{KOVALEV2020}. The viewing angle of the jet is
$\lesssim12^{\circ}$ \citep{FUHRMANN2016,HADA2018}; from the variability at
15~GHz, \citet{LIODAKIS2018} derived a Doppler factor $\delta\simeq5.7$ and a
viewing angle of $\simeq9^{\circ}$. The $\gamma$-ray emitting region, closer to the black hole,
appears to move faster: the modelling of the spectral energy distribution (SED) at the time of the
$\gamma$-ray discovery required a bulk Lorentz factor $\Gamma_{\rm L}=12$ and a viewing angle of
$3^{\circ}$, i.e. $\delta\simeq17$, with the dissipation region at $1.9\times10^{15}$~cm from the
black hole \citep{LAT2009}. With the maximum apparent speed of $\sim9c$, $\delta\simeq17$ implies
$\Gamma_{\rm L}\simeq11$ and $\theta\simeq2.8^{\circ}$, consistent with the SED. At $\gamma$ rays, the flux
can double on time scales as short as $\sim3$~h \citep{PALIYA2014,PALIYA2015}. 
In the narrow-line region (NLR), the [O\,\textsc{iii}] line profile shows evidence
of turbulence, likely due to the interaction of the jet with the gas
\citep{BERTON2016}. The X-ray spectrum in the 0.3--10 keV band is generally
dominated by the corona, with a photon index $\Gamma\sim2$, while a hard tail
($\Gamma\sim1.4$) above a break at a few keV appears when the jet is active
\citep{FOSCHINI2009,FOSCHINI2012}. This behaviour, interpreted as the
interplay between the relativistic jet and the accretion disc, was also
observed in other sources of the sample of 42 flat-spectrum radio-loud NLS1s
studied by \citet{FOSCHINI2015}. A summary of all this information, in the form of a map of the AGN from the
central black hole to the host galaxy, is given in \citet{FOSCHINI2019}, where
the NLR is also proposed as an additional possible site for the production of
high-energy $\gamma$ rays.

\begin{figure}
\centering
\includegraphics[width=0.9\textwidth]{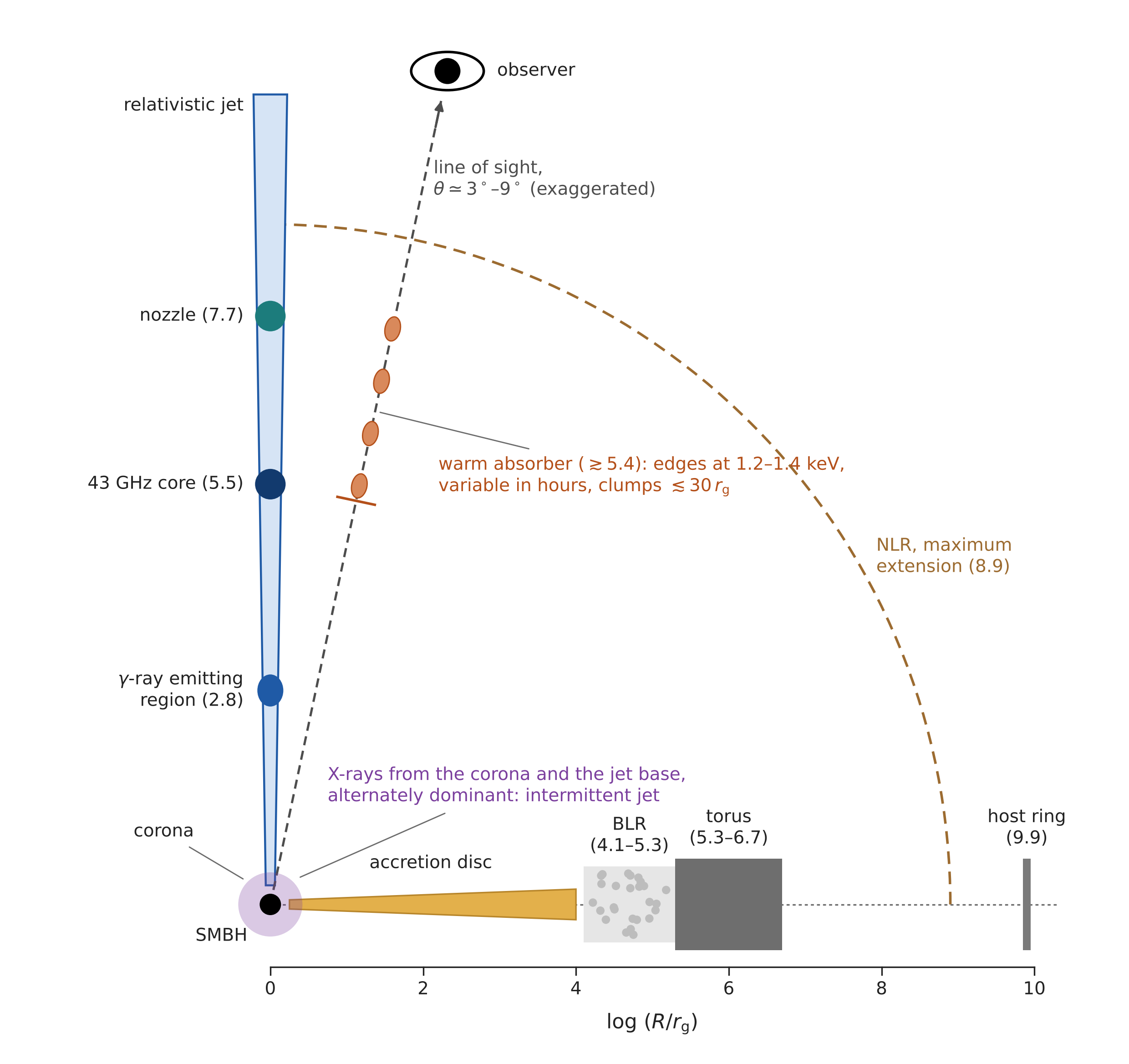}
\caption{\small Map of \src{}, updated from \citet{FOSCHINI2019}. Each component is placed at its
distance from the black hole, $\log(R/r_{\rm g})$ with $r_{\rm g}=3.2\times10^{12}$~cm, along the jet
(vertical), in the plane of the disc (horizontal) or along the line of sight, whose angle with the
jet is exaggerated. From \citet{FOSCHINI2019}: accretion disc, BLR, torus, 43~GHz core, nozzle,
maximum extension of the NLR and ring of the host galaxy. Added: the $\gamma$-ray emitting region,
at $1.9\times10^{15}$~cm \citep{LAT2009}; the X-ray emission of the corona and of the jet base, which
alternately dominate, suggesting intermittent jet activity \citep{ROSA2025}; the warm absorber, with
edges at 1.2--1.4~keV variable on time scales of hours, which requires clumps of size
$\lesssim10^{14}$~cm \citep{FOSCHINI2025}, placed at the escape radius for the velocity of the slow
outflows, $\simeq855$~km~s$^{-1}$ (average of the values from \citealp{MEHDIPOUR2019}), i.e. at $R\gtrsim8\times10^{17}$~cm.}
\label{fig:map}
\end{figure}

The X-ray variability of the source has been further investigated in recent
years. \citet{ROSA2025} analysed 172 \textit{Swift} observations performed
between 2006 and 2023 and identified three distinct zones in the plane of
photon index versus flux, suggesting intermittent jet activity. Ionised
outflows had been found in \textit{XMM-Newton} observations by
\citet{MEHDIPOUR2019}. \citet{FOSCHINI2025} reanalysed all the X-ray
observations performed with \textit{Swift}, \textit{XMM-Newton},
\textit{Chandra} and \textit{Suzaku} between 2006 and 2025, and detected
warm absorption in 44 out of 392 spectra, with the most robust absorption
edges at 1.2--1.4 keV. The edges appear and disappear on time scales of hours, which
requires a compact absorber, of size $r\lesssim10^{14}$~cm \citep{FOSCHINI2025}. These results are
added to the map of \citet{FOSCHINI2019} in Fig.~\ref{fig:map}. In the following, I
adopt a black hole mass $M=2.2\times10^{7}\,M_{\odot}$ \citep{FOSCHINI2019}, $\delta\simeq17$ and
$\Gamma_{\rm L}\simeq12$ for the $\gamma$-ray emitting region, and $\delta\simeq5.7$ for the
parsec-scale radio jet.

The interest in 1H~0323+342 as a possible neutrino source arose after the
association of a high-energy neutrino detected by \emph{IceCube} with a $\gamma$-ray
flare of the blazar TXS~0506+056 in 2017 \citep{ICECUBE2018A}, and the
discovery of an earlier neutrino flare from the same direction in the
archival data of 2014--2015 \citep{ICECUBE2018B}. Prompted by these results,
\citet{ICECUBE2019} applied the same time-dependent likelihood method to five
years of \emph{IceCube} muon-track data (2012 April -- 2017 May), looking for the
most significant neutrino flare in the direction of each of the 1023 objects
of the third catalogue of AGN detected by the LAT \citep[3LAC;][]{ACKERMANN2015}
with declination above $-5^{\circ}$, without any prior information from the
electromagnetic light curves. The time profile of each flare was modelled
with a Gaussian. 1H~0323+342 turned out to be the second most significant direction
after TXS~0506+056: the best-fit flare is centred at MJD~57326.2938 (2015
October 31), with a duration $\hat T_{\rm W}=2\hat T_{\sigma}=1.7\times10^{-3}$~d
($\simeq147$~s), $\hat n_{\rm s}=2.0$ signal events, a spectral index $\Gamma_{\rm \nu}=1.7$
and a pre-trial $p$-value of $1.0\times10^{-4}$. However, the binomial test
applied to the whole set of directions did not reveal a significant excess of
flares with respect to the background of atmospheric neutrinos (final
$p$-value of 0.244 once TXS~0506+056 is excluded), and none of the
individual flares is significant after correcting for the number of trials
\citep{ICECUBE2019,FRANCKOWIAK2020}. \citet{ICECUBE2019} also remarked that
two of the three most significant directions, including 1H~0323+342, have
non-blazar counterparts, although such objects are only 26 out of the 1023
sources searched. Given the a posteriori nature of this remark, they did not
consider it as significant evidence, but suggested that these objects
deserve further investigation.

\citet{FRANCKOWIAK2020} studied the multiwavelength behaviour, from radio to
$\gamma$ rays, of the candidate neutrino sources, including the flare
candidates of \citet{ICECUBE2019}. For each source, they computed the chance
probability $p_{\gamma}$ that the neutrino arrived during a period of
$\gamma$-ray activity equal to or higher than that measured at the arrival
time. In the case of 1H~0323+342, the neutrino flare occurred during a mild
$\gamma$-ray excess, with a peak flux of
$(2.8\pm0.7)\times10^{-7}$~ph~cm$^{-2}$~s$^{-1}$ (0.1--300 GeV), in the time
bin adjacent to the peak, and about one month after a flare in the X-ray,
ultraviolet and optical bands, with $p_{\gamma}=8\%$. Stronger $\gamma$-ray
flares at earlier times were not associated with neutrinos. 1H~0323+342 was
the only source of their sample with good X-ray coverage during the neutrino
flare: the \textit{Swift}/XRT spectrum accumulated between MJD 57263 and
57392 was fitted with a broken power law with a break at $\sim3$~keV, a soft
photon index ($\Gamma_{1}\simeq2.0$) below the break, possibly due to the
corona, and a harder one ($\Gamma_{2}\simeq1.7$) above it. If the
$\gamma$-ray emitting region is located within the BLR, the X-ray photons of
the corona could provide the targets for photohadronic interactions producing
high-energy neutrinos, and, at the same time, absorb the $\gamma$ rays via
pair production. This would explain the steepening of the $\gamma$-ray
spectrum, while the bright and soft X-ray emission would be a further
signature of the process \citep{FRANCKOWIAK2020}. However, considering the
number of sources examined, \citet{FRANCKOWIAK2020} concluded that the low
values of $p_{\gamma}$ found for 1H~0323+342 and for the BL~Lac object
MG3~J225517+2409 ($p_{\gamma}=4\%$) are compatible with the background
expectation.

In 2025 September, the LAT detected renewed $\gamma$-ray activity from
1H~0323+342, with a daily flux of
$(0.9\pm0.2)\times10^{-6}$~ph~cm$^{-2}$~s$^{-1}$ ($E>100$~MeV) on September
20, about 20 times the average value in the 4FGL-DR4 catalogue
\citep{LONGO2025}. A \textit{Swift} observation performed about one day later,
on September 21, found the source in a bright and hard X-ray state, with a photon index of
$1.49\pm0.09$ and a 0.3--10 keV flux of
$(7.0\pm0.4)\times10^{-11}$~erg~cm$^{-2}$~s$^{-1}$, higher than all the
XRT fluxes measured between 2006 and 2018, while the optical and
ultraviolet fluxes were comparable with the brightest states
\citep{DAMMANDO2025}. \emph{IceCube} did not find any significant excess of
neutrinos from the direction of the source between September 20 and 24, and
set a time-integrated upper limit on the muon-neutrino flux, for an $E^{-2}$
spectrum, of $E^{2}dN/dE=5.3\times10^{-2}$~GeV~cm$^{-2}$ at 1~TeV
\citep{MAND2025}.

The present work originated from the comparison of the time of the 2015
neutrino flare with the results of the reanalysis of the X-ray observations
by \citet{FOSCHINI2025}. In that analysis, the \textit{Swift}/XRT spectra of
four consecutive pointings, performed between 2015 October 22 and November
12, required an absorption edge: at about 1.1~keV on October 22, October 31
and November 12, and at about 2.5~keV on November 5. This is the longest
series of consecutive \textit{Swift} observations with absorption edges
among the 181 analysed by \citet{FOSCHINI2025} over 2006--2025, and only two
other \textit{Swift} spectra, in 2013 and 2020, show an edge between 1.0 and
1.2~keV. The neutrino flare of 2015 October 31 therefore falls within a
period of about three weeks in which absorbing gas was repeatedly detected
along the line of sight.

Absorption edges in the soft X-ray band are the signature of ionised gas
along the line of sight. Warm absorbers are common in Seyfert galaxies,
where they are interpreted as outflows of photoionised gas, possibly
originating from the dusty torus \citep{BLUSTIN2005}, and the features near
1~keV observed in some NLS1s have been interpreted as oxygen absorption in
highly relativistic outflows, with velocities of 0.2--0.3$c$ if modelled as
edges \citep{LEIGHLY1997}. In 1H~0323+342, ionised outflows with velocities of about
830--880~km~s$^{-1}$ were detected with \textit{XMM-Newton} \citep{MEHDIPOUR2019}.
Interestingly, \citet{MEHDIPOUR2019} found that the column density of the
ionised wind in radio-loud AGN decreases as the radio loudness of the jet
increases, and suggested that a change in the configuration of the magnetic
field powers either the wind or the jet.

Besides jets and coronae, winds have also been proposed as sites of
cosmic-ray acceleration and neutrino production in AGN, a possibility that
has attracted further interest after the evidence of neutrino emission from
the Seyfert galaxy NGC~1068 \citep{ICECUBE2022}. The shocks driven by
non-relativistic or mildly relativistic outflows could accelerate protons by
diffusive shock acceleration, in analogy with supernova remnants
\citep{LAMASTRA2016}, whereas at relativistic magnetised shocks,
such as those invoked in jet models, efficient acceleration is restricted to
quasi-parallel or weakly magnetised configurations \citep{SIRONI2009}.
Several scenarios have been explored. The forward shock of large-scale
outflows interacting with the interstellar medium could produce $\gamma$
rays and neutrinos via $pp$ collisions, contributing to the extragalactic
backgrounds \citep{LAMASTRA2016,WANGLOEB2016,LIU2018}. At the wind
termination shock of ultra-fast outflows (UFOs), protons could reach EeV
energies and produce neutrinos up to hundreds of PeV, while the associated
$\gamma$ rays above a few tens of GeV would be absorbed by the
optical--ultraviolet photons of the AGN \citep{PERETTI2023}. Closer to the black hole, \citet{INOUE2022} proposed that
the TeV neutrinos of NGC~1068 could be produced in a failed, line-driven
wind, and that $\gamma$ rays could arise where the wind impacts the obscuring
torus, while \citet{MA2025} considered the bow shocks formed by the collision
of fast winds with clumpy clouds in the nuclear region, where the accelerated
protons interact with the cold protons of the outflow, and reproduced the
TeV neutrino fluxes of five Seyfert galaxies associated with neutrinos.
\citet{SAKAI2026} revisited disc winds as a source of the diffuse $\gamma$-ray
and neutrino backgrounds, with a model calibrated on the radio and GeV
emission of nearby Seyfert galaxies and including the constraints on the wind
parameters from \textit{XRISM}.

On these grounds, a wind, with efficient non-relativistic shocks and dense targets
for $pp$ interactions, could be a more effective neutrino source than the
jet. The coincidence between the neutrino flare and the absorption features
prompted me to study the latter in more detail. I reanalysed the
\textit{Swift}/XRT observations of 2015 October--November with the most
recent software and calibration, assessing the significance of the
additional spectral components by means of Monte Carlo simulations
(Sect.~\ref{sec:xrt}), I measured the ultraviolet and optical emission of the accretion disc with the
simultaneous UVOT observations (Sect.~\ref{sec:uvot}), I analysed the \textit{Fermi}-LAT data of the
same period (Sect.~\ref{sec:lat}), I measured the time scales of variability at X-rays and
$\gamma$ rays (Sect.~\ref{sec:lat_var}), and I examined the two \emph{IceCube} events of
2015 October 31 with the public \emph{IceCube} data (Sect.~\ref{sec:icecube}), together with the other
$\gamma$-ray sources compatible with them (Sect.~\ref{sec:icecube:others}). I also compared these
results with the September 2025 outburst, when no neutrinos were detected
(Sects.~\ref{sec:xrt}, \ref{sec:uvot} and \ref{sec:discussion}). The results are discussed in
Sect.~\ref{sec:discussion}, the probability of a chance coincidence in Sect.~\ref{sec:disc:chance}, and a summary is given in Sect.~\ref{sec:final}.

Throughout this work, I adopt a flat $\Lambda$CDM cosmology with $H_{0}=73.5$~km~s$^{-1}$~Mpc$^{-1}$ \citep{CASERTANO}, $\Omega_{\rm m}=0.286$ and $\Omega_{\Lambda}=0.714$. This implies a luminosity distance $D_{\rm L}=269.4$~Mpc for 1H~0323+342.

\section{\textit{Swift}/XRT data analysis}
\label{sec:xrt}
The X-ray Telescope \citep[XRT;][]{BURROWS2005} on board the Neil Gehrels \textit{Swift} Observatory \citep{GEHRELS2004} observed 1H~0323+342 five times between 2015 October 15 and November 12, bracketing the date of the two neutrino events of 2015 October 31 found in the direction of this source by the time-dependent search of \citet{ICECUBE2019} \citep[see also][]{FRANCKOWIAK2020}. All observations were performed in photon-counting (PC) mode; the observation log is reported in Table~\ref{tab:xrt_log}.

The data were reprocessed with \texttt{xrtpipeline}, part of the XRT Data Analysis Software (XRTDAS v 3.7.2, \citealp{CAPALBI2005}) distributed with \texttt{HEASoft v 6.37.1}, using the calibration files of the \texttt{CALDB} release 20260327 and the standard procedures. To avoid pile-up, the core of the point-spread function (PSF) was excluded and the counts were extracted from an annulus centred on the source, with inner and outer radii of 4 and 20 pixels (9.4 and 47~arcsec, respectively; 1~pixel $=2.36$~arcsec, \citealp{EVANS2014}). Each spectrum was grouped to have at least 20 counts per bin in the 0.3--10 keV band, with the residual channels at the high-energy end merged into the last bin, and fitted with \texttt{xspec} \citep[v13.0.1;][]{ARNAUD1996} using the $\chi^2$ statistic. With so few counts per bin, the standard $\chi^2$, in which the variance of each bin is estimated from the observed counts, is biased \citep[e.g.][]{HUMPHREY2009}. I therefore estimated the variance from the counts predicted by the model (Pearson's $\chi^2$; \texttt{weight model} in \texttt{xspec}). 

\begin{table}
\caption{\small Log of the \textit{Swift}/XRT observations of 1H~0323+342. MJD$_{\rm start}$ is the start time of the observation; the exposure is the net exposure time; the counts are those collected in the extraction annulus in the 0.3--10 keV band; $N_{\rm bin}$ is the number of spectral bins after grouping to at least 20 counts per bin.}
\label{tab:xrt_log}
\centering
\small
\medskip
\setlength{\tabcolsep}{2.5pt}
\begin{tabular}{lccccc}
\hline\hline
ObsID & Date & MJD$_{\rm start}$ & Exp.\ (s) & Counts & $N_{\rm bin}$ \\
\hline
00036533068 & 2015-10-15 & 57310.90 & 1731 & 365 & 18 \\
00036533069 & 2015-10-22 & 57317.22 & 2048 & 494 & 23 \\
00034137001 & 2015-10-31 & 57326.71 & 4952 & 930 & 43 \\
00036533071 & 2015-11-05 & 57331.05 & 2607 & 346 & 17 \\
00036533072 & 2015-11-12 & 57338.21 & 2068 & 322 & 15 \\
\hline
\end{tabular}
\end{table}

All the models include the Galactic absorption, described by the \texttt{tbabs} model in \texttt{xspec} with the column density fixed to $N_{\rm H}=1.17\times10^{21}$~cm$^{-2}$ \citep{HI4PI}, the abundances of \citet{WILMS2000} and the photoionisation cross-sections of \citet{VERNER1996}. The intrinsic
components were computed at the redshift of the source, $z=0.063$, so that the energies of the spectral features quoted below refer to the rest frame.

I tested three models of increasing complexity:
\begin{enumerate}
\item a power law (PL; \texttt{tbabs*zpowerlw}) with photon index $\Gamma$;
\item a broken power law (BPL; \texttt{tbabs*zbknpower}), with photon index $\Gamma_1$ below and $\Gamma_2$ above the break energy $E_{\rm b}$;
\item a power law with an absorption edge (PL$\times$edge; \texttt{tbabs*zedge*zpowerlw}) above the threshold energy $E_{\rm c}$, with optical depth $\tau$ at threshold.
\end{enumerate}

Uncertainties are given at the 90\% confidence level for one parameter of interest ($\Delta\chi^2=2.706$). X-ray fluxes, $F_{\rm X}$, refer to the observer-frame 0.3--10 keV band, unless another band is specified, and are corrected for the Galactic absorption. Given the small redshift, the differences with rest-frame flux are negligible.

A model more complex than the PL was adopted only when the improvement of the fit was significant at a confidence level of at least 99\%. The $F$-test is not formally applicable to either comparison \citep{PROTASSOV2002}: for the BPL, $E_{\rm b}$ is undefined when $\Gamma_1=\Gamma_2$; for the edge, the null hypothesis ($\tau=0$) lies on the boundary of the parameter space and $E_{\rm c}$ is undefined under it. I therefore calibrated the distribution of $\Delta\chi^2=\chi^2_{\rm PL}-\chi^2_{\rm alt}$ with Monte Carlo simulations (parametric bootstrap). For each observation, I simulated $N$ spectra from the best-fit PL folded through the instrumental response, with the same exposure and Poisson noise. Each simulated spectrum was grouped with the same criterion and fitted with the same procedure applied to the real data,
including the grid search over $E_{\rm b}$ and $E_{\rm c}$ (25 and 45 trial energies over the same ranges), and the observed $\Delta\chi^2$ was recomputed with the identical procedure. In this way, the number of trials implied by the search over the energy of the feature (the look-elsewhere effect) is included in the calibration. The significance is $1-p$, with $p=(n+1)/(N+1)$, where $n$ is the number of simulated spectra with $\Delta\chi^2$ greater than or equal to the observed value. I ran
$N=1000$ simulations for each observation, extended to $N=3000$ for ObsIDs 00034137001 and 00036533072, whose $p$-values are close to the threshold. When both the BPL and the edge model exceeded the threshold, I adopted the one with the lower $\chi^2$. For reference, Table~\ref{tab:xrt_fits} also reports the $F$-test probabilities.

The adopted models are listed in Table~\ref{tab:xrt_fits}. Over the four weeks covered by the observations, the 0.3--10 keV flux corrected for the Galactic absorption varied between 2.0 and $3.4\times10^{-11}$~erg~cm$^{-2}$~s$^{-1}$, and the photon index between 1.7 and 2.2. The PL provides an adequate fit to the spectra of 2015 October 15 and November 5 (ObsIDs 00036533068 and 00036533071): neither the BPL nor the edge reaches the 99\% threshold (Monte Carlo significance $\leq89\%$). In the observations of October 22 and October 31 (ObsIDs 00036533069 and 00034137001), an absorption edge improves the fit by $\Delta\chi^2=17.9$ and 11.5, respectively, for two additional parameters, corresponding to a significance $>99.9\%$ and 99.1\%. The two threshold energies, $E_{\rm c}=1.071^{+0.074}_{-0.053}$ and $1.046^{+0.062}_{-0.081}$ keV, are consistent with each other, with a weighted mean of $E_{\rm c}=1.06\pm0.05$ keV; the optical depths, $\tau=0.99^{+0.39}_{-0.41}$ and $0.56^{+0.29}_{-0.28}$, are also consistent within the uncertainties. The BPL improves these two fits as well, but to a lesser extent ($\Delta\chi^2=10.3$ and 9.3; significance 99.1\% and 98.4\%). In the spectrum of November 12 (ObsID 00036533072), the BPL is preferred to the PL at 99.4\% confidence ($\Delta\chi^2=10.6$), with a soft photon index
below $E_{\rm b}\simeq1.2$ keV ($\Gamma_1\simeq2.6$) and a harder one above it ($\Gamma_2\simeq1.6$). An edge with $E_{\rm c}=1.08^{+0.11}_{-0.17}$ keV, consistent with those found in the two previous observations, gives an almost identical improvement ($\Delta\chi^2=10.1$), with a Monte Carlo significance of 98.5\%, just below the adopted threshold. I therefore adopt the BPL for this spectrum and regard the presence of the edge as marginal.

These results are consistent with those obtained by \citet{FOSCHINI2025} with older versions of the software and calibration files and the same \texttt{zedge} model, who found edges at rest-frame energies $E_{\rm c}=1.08\pm0.06$, $1.06^{+0.06}_{-0.07}$ and $1.10\pm0.13$~keV, with $\tau=1.03^{+0.46}_{-0.40}$, $0.57^{+0.30}_{-0.27}$ and
$0.89^{+0.61}_{-0.51}$, on October 22, October 31 and November 12, respectively (uncertainties at the 90\% confidence level, as in the present work). However, in the spectrum of November 5, \citet{FOSCHINI2025} found an edge at $2.50^{+0.30}_{-0.21}$~keV, which is not confirmed by the present analysis (Monte Carlo significance $\leq89\%$).

\begin{table}
\caption{\small Adopted models for the \textit{Swift}/XRT spectra of 1H~0323+342 for the 2015 October--November observations. PL: \texttt{tbabs*zpowerlw}; PL$\times$edge: \texttt{tbabs*zedge*zpowerlw}; BPL: \texttt{tbabs*zbknpower}, with $N_{\rm H}$ fixed to the Galactic value. $\Gamma_1$ is the photon index of the PL, or the index below the break for the BPL; $E$ is the rest-frame threshold energy of the edge ($E_{\rm c}$) or break energy ($E_{\rm b}$); $K$ is the normalisation at 1 keV, in units of
$10^{-3}$~ph~cm$^{-2}$~s$^{-1}$~keV$^{-1}$; $\chi^2_{\rm PL}$ is the $\chi^2$ of the PL fit to the same spectrum; Signif.\ is the Monte Carlo significance of the adopted model with respect to the PL, with the $F$-test value in parentheses; $F_{\rm X}$ is the 0.3--10 keV flux corrected for the Galactic absorption, in units of $10^{-11}$~erg~cm$^{-2}$~s$^{-1}$. Uncertainties are at the 90\% confidence level.}
\label{tab:xrt_fits}
\centering
\medskip
\scriptsize 
\setlength{\tabcolsep}{3pt}
\begin{tabular}{llccccccccc}
\hline\hline
ObsID & Model & $\Gamma_1$ & $\Gamma_2$ & $E$ & $\tau$ & $K$ &
$\chi^2/{\rm dof}$ & $\chi^2_{\rm PL}/{\rm dof}$ & Signif. & $F_{\rm X}$ \\
 & & & & (keV) & & & & & (\%) & \\
\hline
00036533068 & PL & $1.96\pm0.13$ & -- & -- & -- &
  $5.52^{+0.58}_{-0.53}$ & 15.75/16 & -- & -- & $2.82^{+0.28}_{-0.25}$ \\[2pt]
00036533069$^{a}$ & PL$\times$edge & $2.17\pm0.11$ & -- &
  $1.071^{+0.074}_{-0.053}$ & $0.99^{+0.39}_{-0.41}$ &
  $8.11^{+0.65}_{-0.61}$ & 11.56/19 & 29.48/21 & $>99.9$ (99.99) &
  $3.41^{+0.29}_{-0.24}$ \\[2pt]
00034137001$^{a}$ & PL$\times$edge & $1.82\pm0.08$ & -- &
  $1.046^{+0.062}_{-0.081}$ & $0.56^{+0.29}_{-0.28}$ &
  $4.91^{+0.29}_{-0.27}$ & 30.93/39 & 42.41/41 & 99.1 (99.8) &
  $2.64^{+0.17}_{-0.15}$ \\[2pt]
00036533071 & PL & $1.71\pm0.13$ & -- & -- & -- &
  $3.15^{+0.37}_{-0.33}$ & 15.48/15 & -- & -- & $1.96^{+0.22}_{-0.19}$ \\[2pt]
00036533072$^{b}$ & BPL & $2.59^{+0.55}_{-0.40}$ & $1.57^{+0.23}_{-0.24}$ &
  $1.20^{+0.48}_{-0.36}$ & -- & $3.49^{+0.58}_{-0.86}$ & 9.75/11 &
  20.34/13 & 99.4 (98.2) & $2.49^{+0.38}_{-0.31}$ \\
\hline
\end{tabular}
\par\smallskip
\begin{minipage}{0.95\textwidth}
\footnotesize
$^{a}$~Removing the edge, the flux of the continuum is
$3.69^{+0.36}_{-0.26}$ (00036533069) and $2.77^{+0.20}_{-0.16}$
(00034137001).
$^{b}$~With the PL: $\Gamma=1.91\pm0.13$, $F_{\rm X}=2.12^{+0.22}_{-0.20}$.
\end{minipage}
\end{table}

\begin{table}[h]
\caption{\small \textit{Swift}/XRT observations of 2025 September--October (ObsIDs 00035372003--008, of which the last three digits are given). MJD$_{\rm start}$, the exposure, the counts and the extraction annulus are defined as in Table~\ref{tab:xrt_log}. All the spectra are fitted by a PL (\texttt{tbabs*zpowerlw}); $\Gamma$ and $F_{\rm X}$ (the 0.3--10 keV flux corrected for the Galactic absorption, in units of $10^{-11}$~erg~cm$^{-2}$~s$^{-1}$) are from the fit with the Pearson $\chi^2$. $\chi^2_{\rm PL}$, $\Delta\chi^2$ and the significances (in parentheses, in per cent) are given for the standard (S) and Pearson (P) $\chi^2$. Free edge: $E_{\rm c}$ of the best edge, with the $F$-test probability (S) and the Monte Carlo significance (P). Edge at 1.06~keV: optical depth (P), with the asymptotic significance for one parameter at the boundary (S; \citealp{CHERNOFF1954}) and the Monte Carlo significance (P). Uncertainties are at the 90\% confidence level; upper limits are given when $\tau$ is consistent with zero.}
\label{tab:xrt2025}
\centering
\medskip
\scriptsize
\setlength{\tabcolsep}{2.2pt}
\resizebox{\textwidth}{!}{%
\begin{tabular}{lccccccccccccc}
\hline\hline
 & & & & & & & & \multicolumn{3}{c}{Free edge} & \multicolumn{2}{c}{Edge at 1.06 keV} \\
ObsID & Date & MJD$_{\rm start}$ & Exp. (s) & Counts & $\Gamma$ & $F_{\rm X}$ & $\chi^2_{\rm PL}$ (S/P)/dof &
$E_{\rm c}$ (keV) & $\Delta\chi^2$ (S) & $\Delta\chi^2$ (P) & $\tau$ & $\Delta\chi^2$ (S/P) \\
\hline
003 & 2025-09-21 & 60939.95 & 2600 & 1172 & $1.54\pm0.07$ & $8.25^{+0.51}_{-0.47}$ & 43.0/45.0/52 & $0.96^{+0.12}_{-0.12}$ & 7.4 (99.1) & 7.1 (88.9) & $0.33^{+0.26}_{-0.24}$ & 3.6 (97.2)/5.0 (98.0) \\
004 & 2025-09-25 & 60943.13 & 1751 & 563 & $2.05\pm0.10$ & $4.70^{+0.35}_{-0.32}$ & 27.1/29.8/24 & $0.96^{+0.11}_{-0.07}$ & 7.7 (97.4) & 9.3 (97.1) & $0.53^{+0.34}_{-0.34}$ & 5.0 (98.7)/6.9 (99.7) \\
005 & 2025-09-27 & 60945.19 & 1718 & 684 & $2.06\pm0.10$ & $5.61^{+0.38}_{-0.35}$ & 22.7/25.5/29 & 1.00 & 2.9 (84.5) & 2.8 (42.2) & $<0.56$ & 2.2 (93.2)/2.0 (92.5) \\
006 & 2025-10-08 & 60956.45 & 847 & 167 & $1.58\pm0.19$ & $3.13^{+0.54}_{-0.43}$ & 10.9/10.8/6 & 1.43 & 4.8 (69.0) & 3.0 (61.5) & $<0.71$ & 0.05 (58.8)/0.03 (57.2) \\
007 & 2025-10-13 & 60961.68 & 1339 & 186 & $2.04\pm0.18$ & $1.79^{+0.24}_{-0.21}$ & 5.5/6.8/7 & 0.66 & 2.3 (74.9) & 3.9 (78.8) & $<0.90$ & 0.2 (66.1)/0.7 (83.3) \\
008 & 2025-10-17 & 60965.17 & 1349 & 178 & $2.00\pm0.20$ & $1.92^{+0.28}_{-0.23}$ & 5.2/6.0/6 & 0.74 & 2.5 (71.8) & 2.9 (64.2) & $<1.03$ & 0.8 (81.6)/1.0 (83.2) \\
\hline
\end{tabular}}
\end{table}

For the comparison with the $\gamma$-ray outburst of 2025 September, where neutrinos were also searched \citep{MAND2025}, I analysed with the same procedure the six XRT
observations performed between 2025 September 21 and October 17 (ObsIDs 00035372003--008; Table~\ref{tab:xrt2025}), all in PC mode, extracting the counts from the same annulus. The PL provides an adequate fit to all the spectra. The photon index was $1.54\pm0.07$ on September 21, at the highest flux, $2.05$--$2.06$ on September 25 and 27, $1.58\pm0.19$ on October 8 and $2.0$ in the last two observations, while the flux decreased from $8.3$ to $1.8\times10^{-11}$~erg~cm$^{-2}$~s$^{-1}$. On September 21, the photon index agrees with the value $1.49\pm0.09$ reported by \citet{DAMMANDO2025} for the same observation (dated September 22 there, since it ended at 00:35~UT of that day), while the flux is 18\% higher than their value, $(7.0\pm0.4)\times10^{-11}$~erg~cm$^{-2}$~s$^{-1}$, which is also corrected for the Galactic absorption. The difference probably arises from the treatment of pile-up and of the bad columns of the CCD, which cover up to 48\% of the PSF in the first snapshot (Sect.~\ref{sec:lat_var}) and are corrected here through the exposure map; neither correction is specified in that report. Neither the BPL nor the edge reaches the 99\% threshold in any spectrum, with either weighting. The largest improvement was obtained on September 25, with an edge at $E_{\rm c}=0.96$ (0.89--1.07)~keV and $\tau=0.68$ ($\Delta\chi^2=9.3$,
Monte Carlo significance 97.1\%; $\Delta\chi^2=7.7$ with the standard $\chi^2$). On September 21, an edge at $E_{\rm c}=0.96$ (0.84--1.08)~keV improves the fit by $\Delta\chi^2=7.1$ (88.9\%). These threshold energies are consistent with that found in 2015, $E_{\rm c}=1.06\pm0.05$~keV. Since the energy of the 2015 edge is known a priori, I also fitted an edge with $E_{\rm c}$ fixed at 1.06~keV, which involves no search over the energy of the feature. With the Pearson $\chi^2$, its Monte Carlo significance is 99.7\% on September 25 ($\tau=0.53$, 0.19--0.87; $\Delta\chi^2=6.9$) and 98.0\% on September 21 ($\tau=0.33$, 0.09--0.59; $\Delta\chi^2=5.0$), and for the six spectra together the probability of a chance improvement is 0.2\%. Unlike those of 2015, however, these results depend on the weighting of the $\chi^2$: with
the standard $\chi^2$, the improvements are smaller ($\Delta\chi^2=5.0$ and 3.6; asymptotic significance 98.7\% and 97.2\%), and the probability for the six spectra together is 1.2\%. The $C$-statistic \citep{CASH1979} gives intermediate values ($\Delta C=6.6$ and 4.6 on September 25 and 21). Edges fixed at the thresholds of O\,\textsc{vii} and O\,\textsc{viii} are not significant once the twelve trials are taken into account ($\Delta\chi^2\leq5.3$); the 90\% upper limits on the optical depth range from 0.3 to 2.1 for O\,\textsc{vii} and from 0.4 to 1.3 for O\,\textsc{viii}.

To conclude, in 2025 no additional component is required with the criterion adopted for 2015, in agreement with \citet{FOSCHINI2025}. There is, at most, a marginal indication, at 97--99.7\% depending on the statistic, of an edge at the energy found in 2015 in the first days of the outburst, with an optical depth of 0.3--0.5, about half of the largest values of 2015 (0.9--1.0).

\section{\textit{Swift}/UVOT data analysis}
\label{sec:uvot}

The UltraViolet/Optical Telescope \citep[UVOT;][]{ROMING2005} observed \src{} simultaneously with XRT
in all the observations of 2015 and 2025 (Tables~\ref{tab:xrt_log} and \ref{tab:xrt2025}), with the
six filters $V$, $B$, $U$, UVW1, UVM2 and UVW2, in one to three exposures per filter. I performed
aperture photometry on each of the 136 exposures with \texttt{uvotsource} (HEASoft v~6.37.1), with a
circular source region of 5$''$ radius centred on the radio position and a background annulus with
radii of 27.5$''$ and 32$''$, outside the host galaxy and avoiding a field star at
36$''$. The task corrects the count rates for coincidence loss \citep{POOLE2008}, for the
large-scale variations of the detector sensitivity and for its decline with time, and converts them to
AB magnitudes with the zero points of \citet{BREEVELD2011}. The corrections for the decline of the
sensitivity are 11--28\% in 2015 and 18--42\% in 2025, the largest ones in UVW2. Seven UV exposures
fall on small regions of the detector with reduced sensitivity, flagged by \texttt{uvotsource}, and
were excluded; among them, both exposures with UVW1 and UVM2 of 2025 September~21. The rates of the
exposures of each observation were averaged with weights inversely proportional to their variances.
Within single observations, the rates are consistent with being constant ($p\geq0.01$), except in
the $U$ filter on 2025 September~21 (a change by 14\% in 1.6~h, $p=0.005$); on 2015 October~31, the
UVM2 flux decreased by 8.5\% in 1.6~h, about 10~h after event~2 (Sect.~\ref{sec:icecube}), but only
at $2.3\sigma$. The magnitudes are listed in Table~\ref{tab:uvot}. To derive flux densities and
luminosities, I corrected them for the Galactic extinction, $A_V=0.578$ \citep{SCHLAFLY2011}, with the
extinction law of \citet{CARDELLI1989} for $R_V=3.1$ at the central wavelength of each filter, as in \citet{ROSA2025}.

\begin{table}
\caption{\small \textit{Swift}/UVOT AB magnitudes of \src{} in a 5$''$ aperture, corrected for
coincidence loss and for the variations of the detector sensitivity, but not for the Galactic
extinction. The uncertainties, including the systematic ones, are 0.03--0.07~mag. On 2025
September~21, the exposures with UVW1 and UVM2 fell on detector regions with reduced sensitivity and were excluded.}
\label{tab:uvot}
\centering
\small
\setlength{\tabcolsep}{4pt}
\begin{tabular}{llcccccc}
\hline\hline
ObsID & Date & UVW2 & UVM2 & UVW1 & $U$ & $B$ & $V$ \\
\hline
00036533068 & 2015-10-15 & 17.34 & 17.40 & 16.87 & 16.13 & 15.94 & 15.53 \\
00036533069 & 2015-10-22 & 17.30 & 17.39 & 16.89 & 16.14 & 15.96 & 15.58 \\
00034137001 & 2015-10-31 & 17.51 & 17.55 & 17.02 & 16.24 & 15.95 & 15.54 \\
00036533071 & 2015-11-05 & 17.59 & 17.62 & 17.07 & 16.30 & 16.01 & 15.64 \\
00036533072 & 2015-11-12 & 17.43 & 17.51 & 16.99 & 16.21 & 16.02 & 15.60 \\[2pt]
00035372003 & 2025-09-21 & 17.17 & --    & --    & 16.06 & 15.75 & 15.41 \\
00035372004 & 2025-09-25 & 17.21 & 17.29 & 16.74 & 16.16 & 15.90 & 15.56 \\
00035372005 & 2025-09-27 & 17.10 & 17.16 & 16.68 & 16.07 & 15.78 & 15.58 \\
00035372006 & 2025-10-08 & 17.44 & 17.42 & 16.93 & 16.24 & 15.95 & 15.74 \\
00035372007 & 2025-10-13 & 17.48 & 17.45 & 16.96 & 16.29 & 15.95 & 15.68 \\
00035372008 & 2025-10-17 & 17.43 & 17.52 & 16.89 & 16.29 & 16.00 & 15.75 \\
\hline
\end{tabular}
\end{table}

\begin{figure}
\centering
\includegraphics[width=\textwidth]{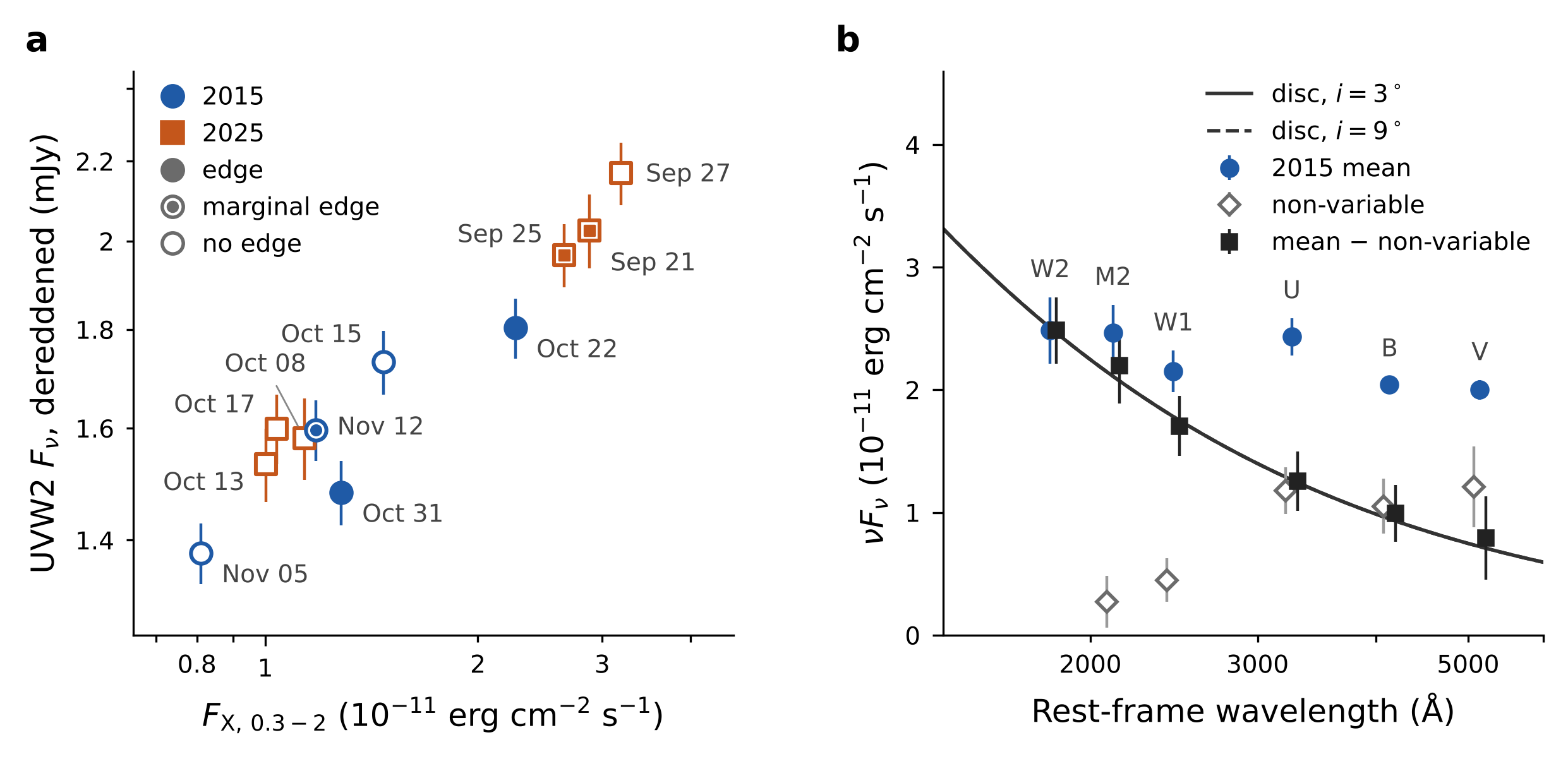}
\caption{\small (a) Dereddened UVW2 flux density of \src{} versus the 0.3--2~keV X-ray flux of the
same \textit{Swift} observation (2015: continuum with the edge removed, Table~\ref{tab:xbands}; 2025:
power-law fits), with $1\sigma$ uncertainties on the UV flux. Circles: 2015; squares: 2025. Filled
symbols: edge required at $\geq99\%$ confidence; symbols with a dot: marginal edge; open symbols: no
edge. (b) Mean dereddened UV--optical spectral energy distribution of the five observations of 2015
(circles), with the standard deviation between them; non-variable component, given by the intercepts of
the linear relations between the flux density in each filter and that in UVW2 (open diamonds; lower
limits); mean minus the non-variable component (squares); standard disc model
($M=2.2\times10^{7}\,M_{\odot}$, inner radius $6\,r_{\rm g}$) fitted to the latter, seen at $3^{\circ}$
(solid line) and $9^{\circ}$ (dashed line; the two curves almost coincide).}
\label{fig:uvot}
\end{figure}

The dereddened UVW2 flux density varied between 1.38 and 1.80~mJy in 2015 and between 1.53 and
2.17~mJy in 2025, when it was higher than in any of the observations of 2015 during the first week of
the outburst (September 21--27). It is correlated with the soft (0.3--2~keV) X-ray flux of the same
observation (Fig.~\ref{fig:uvot}a): the Spearman rank correlation coefficient is 0.90 in 2015
($p=0.04$) and 0.94 in 2025 ($p=0.005$), and the Pearson coefficient of the logarithms of the eleven
pairs is 0.96 ($p<10^{-5}$). The soft X-ray flux varies about three times more than the UV flux, in
logarithm. The UV emission therefore traces the same component that dominates the soft X-rays, the
accretion disc and its corona.

The UV--optical spectral energy distribution is flat in $\nu F_\nu$ between UVW2 and $V$
(Fig.~\ref{fig:uvot}b), flatter than that of a standard disc: the $U$, $B$ and $V$ fluxes exceed
the disc model by a factor of about two. The variability allows the components to be separated. For
each filter, I fitted the flux densities of the eleven observations as a linear function of the UVW2
flux density. The slopes, $1.04\pm0.10$ (UVM2), $0.95\pm0.09$ (UVW1), $0.87\pm0.13$ ($U$), $0.92\pm0.19$
($B$) and $0.82\pm0.35$ ($V$), correspond to a variable component with $F_\nu\propto\nu^{0.15\pm0.14}$,
consistent with the slope of the disc model between UVW2 and $V$ (0.20), and with $\nu^{1/3}$ within
the uncertainty on the extinction ($\pm0.1$~mag in $A_V$ changes the slope by $\pm0.15$). A synchrotron
spectrum with $F_\nu\propto\nu^{-1.5}$ would require slopes from 1.3 (UVM2) to 4.8 ($V$). The excess
is therefore due to a component that does not follow the UV flux, which accounts for at least 12, 23,
53, 55 and 66\% of the flux in UVM2, UVW1, $U$, $B$ and $V$, respectively, in the faintest observation,
as expected from the host galaxy, the Balmer continuum, the Fe\,\textsc{ii} emission and the emission
lines (the broad Mg\,\textsc{ii} and H$\beta$ lines in UVW1 and $V$, respectively, and the narrow [O\,\textsc{iii}] line in $V$). In the optical, its colour,
$B-V\simeq0.5$ (Vega system), is that of a late-type galaxy, consistent with the blue colour of the host
measured by \citet{ANTON2008}: their $B-R$ profile reaches at most 1.25 between 3 and 6$''$ from the
nucleus, i.e. 0.95 after correcting for the Galactic extinction [$E(B-R)=0.30$], and they attributed
it to star formation in the ring and around the nucleus. The flattening of the SED towards the red is
therefore mostly due to the host galaxy. In $U$, however, the constant component is much bluer than
any galaxy ($U-B\simeq-1.0$, Vega system), and must be dominated by the Balmer continuum and the Fe\,\textsc{ii}
emission. Once the constant component is subtracted, the SED from UVW2 to $V$ is consistent with a
standard disc (Fig.~\ref{fig:uvot}b).

The jet contributes to the optical emission during the $\gamma$-ray flares: \citet{ITOH2014} measured
an optical polarisation of up to $2.9\pm0.5$\% in the $R_{\rm C}$ band during the $\gamma$-ray flare of
2013, compared with 0--1\% in quiescence, while the UVW2 flux remained constant. In the present data,
the $V$ fluxes scatter around the relation with UVW2 more than expected from their uncertainties
($\chi^2=32.7$ for 9 degrees of freedom), and in 2025 their residuals follow the $\gamma$-ray flux (the
Spearman coefficient is 1.00 for the six observations, $p\simeq0.003$). If a term proportional to the
highest daily $\gamma$-ray flux of the preceding two days, or to the 2--10~keV flux, is added to the
relation, the jet contributes 0.5--0.8~mJy in $V$ (12--18\% of the flux, $p\simeq0.06$) and
0.3--0.5~mJy in $B$ (8--15\%, $p=0.01$--0.05) on 2025 September~21, near the $\gamma$-ray maximum,
whereas in $U$ and in the UV filters the term is consistent with zero. The spectrum of this component
is steep ($F_\nu\propto\nu^{-1.6}$ to $\nu^{-2.7}$ between $B$ and $V$), so that it contributes
$\lesssim3$--8\% in UVW2, within the uncertainty adopted for the disc fit.

I therefore estimated the luminosity of the
disc from the UV filters alone, with a standard multi-temperature disc
\citep{SHAKURA1973} with $M=2.2\times10^{7}\,M_{\odot}$ \citep{FOSCHINI2019}, inner radius
$6\,r_{\rm g}$, seen at $3^{\circ}$ or $9^{\circ}$, the viewing angles of the $\gamma$-ray emitting
region and of the parsec-scale jet (Sect.~\ref{sec:intro}), and an uncertainty of 5\% added to the
fluxes. For each observation, the disc luminosity, $L_{\rm disc}=\dot{M}c^{2}/12$, is
$(5.4$--$10.3)\times10^{44}$~erg~s$^{-1}$ if the model is fitted to UVW2 alone, and
$(6.5$--$11.9)\times10^{44}$~erg~s$^{-1}$ if it is fitted to the three UV filters; the two viewing angles
give values that differ by less than 2\%. The average of 2015 is
$L_{\rm disc}\simeq(6.7$--$7.9)\times10^{44}$~erg~s$^{-1}$, i.e. 0.24--0.28 times the Eddington
luminosity, and the fit to the six filters after the subtraction of the constant component gives
$(6.7$--$6.8)\times10^{44}$~erg~s$^{-1}$. Changing the extinction by $\pm0.1$~mag in $A_V$ changes these values to
$(5$--$10)\times10^{44}$~erg~s$^{-1}$. This model neglects the rotation of the black hole. With
a relativistic disc \citep{PAGE1974} truncated at the innermost stable circular orbit of the Kerr
metric, the average of 2015 is $(5.3$--$6.2)\times10^{44}$~erg~s$^{-1}$ (0.19--0.22~$L_{\rm Edd}$) for
a dimensionless spin $a_{*}=0$ (inner radius $6\,r_{\rm g}$), and
$(0.96$--$1.15)\times10^{45}$~erg~s$^{-1}$ (0.35--0.41~$L_{\rm Edd}$) for $a_{*}=0.8$
($2.9\,r_{\rm g}$), which bracket the range of spin suggested by the fits of the SED of \src{}
\citep[$a_{*}\lesssim0.8$;][]{LANDT2017}. The disc luminosity is
about five times the value estimated by \citet{FOSCHINI2015}, $1.4\times10^{44}$~erg~s$^{-1}$ in the
adopted cosmology. The disc emits $(4$--$9)\times10^{44}$~erg~s$^{-1}$ in the ionising band (1--1000~Ryd)
[$(3.4$--$9.5)\times10^{44}$~erg~s$^{-1}$ with the relativistic models for $a_{*}=0$--0.8], to
which the corona adds $(2$--$3.5)\times10^{44}$~erg~s$^{-1}$ between 0.3 and 13.6~keV, for a total
ionising luminosity $L_{\rm ion}\simeq(6$--$12)\times10^{44}$~erg~s$^{-1}$.

The accretion rate corresponding to $L_{\rm disc}$ is
$\dot{m}=\dot{M}c^{2}/L_{\rm Edd}\simeq3$--4 on average in 2015, independently of the spin, and 2--5 in
the individual observations. At these rates, a slim disc would not change the disc luminosity estimated
above: photon trapping affects only the region within $\simeq\dot{m}\,r_{\rm g}\simeq2$--$5\,r_{\rm g}$,
which is inside the innermost stable orbit for $a_{*}=0$ ($6\,r_{\rm g}$) and extends at most to 1.7
times its radius for $a_{*}=0.8$ ($2.9\,r_{\rm g}$), and for $\dot{m}\lesssim10$ the accretion time is
longer than the photon diffusion time at all radii \citep{KAWAGUCHI2003}. Moreover, half of the UVW2
and $V$ flux of the model is emitted beyond 90 and 350~$r_{\rm g}$, respectively, where the slim disc does not differ from the standard one. The
accretion rate of \src{} is, however, at the lower boundary of the range,
$3\lesssim\dot{m}\lesssim300$, in which \citet{KAWAGUCHI2003} found the highly variable NLS1s and
suggested transitions between standard and slim discs driven by the thermal instability, in line with the
intermittent activity proposed by \citet{ROSA2025}.

\section{\texorpdfstring{\Fermi}{Fermi}-LAT data analysis}
\label{sec:lat}
I analysed Pass~8 data \citep[P8R3;][]{BRUEL2018} of the Large Area Telescope \citep[LAT;][]{ATWOOD2009} on board \Fermi{} collected between 2015 October~15 00:00 and November~15 00:00 UTC (MJD 57310--57341), a 31-day interval that contains the time of the \emph{IceCube} neutrino flare (Sect.~\ref{sec:icecube}). I selected events of the SOURCE class with reconstructed energies between 100~MeV and 100~GeV within a circular region of interest (ROI) of $10^\circ$ radius centred on the radio coordinates of \src{} ($\alpha_{\rm J2000} = 51.1715^\circ$, $\delta_{\rm J2000} = +34.1794^\circ$). Events with zenith angles larger than $90^\circ$ were discarded to limit the contamination from the Earth limb, and only time intervals with good data quality were retained (\texttt{DATA\_QUAL>0 \&\& LAT\_CONFIG==1}). I used the \texttt{P8R3\_SOURCE\_V3} instrument response functions and the \texttt{Fermitools v 2.5.3} \citep{FERMITOOLS2019}. All the data, with different time intervals, were analysed with an unbinned maximum-likelihood fit (\texttt{gtlike}, \citealp{MATTOX1996}), with the \texttt{DRMNFB} optimiser followed by \texttt{NEWMINUIT}. The analysis parameters are summarised in Table~\ref{tab:lat_setup}.

\begin{table}
\centering
\caption{\small Parameters of the \Fermi-LAT analysis.}
\label{tab:lat_setup}
\small
\begin{tabular}{ll}
\toprule
Parameter & Value \\
\midrule
Time interval & 2015-10-15 00:00 -- 2015-11-15 00:00 UTC (MJD 57310--57341) \\
Mission elapsed time & 466560004 -- 469238404 s \\
Energy range & 100~MeV -- 100~GeV \\
Event class and type & P8R3 SOURCE, FRONT+BACK \\
Instrument response functions & \texttt{P8R3\_SOURCE\_V3} \\
ROI centre and radius & $(51.1715^\circ, +34.1794^\circ)$, $10^\circ$ \\
Maximum zenith angle & $90^\circ$ \\
Source catalogue & 4FGL-DR4 \citep{BALLET2023} \\
Point sources in the model & 51 within the ROI (background: free normalisation) \\
Galactic diffuse model & \texttt{gll\_iem\_v07}, normalisation and index free \\
Isotropic template & \texttt{iso\_P8R3\_SOURCE\_V3\_v1}, normalisation free \\
Spectral model of \src{} & power law, $F_\gamma$ (0.1--100~GeV) free, $\Gamma=2.82$ fixed \\
Free parameters & 54 \\
Optimisers & \texttt{DRMNFB}, then \texttt{NEWMINUIT} \\
Light-curve bins & Good Time Intervals (GTI), 3, 6, 12 and 24~h; adaptive ($\mathrm{TS}\geq9$) \\
Upper limits & Bayesian, 95\% confidence, for $\mathrm{TS}<9$ \citep{HELENE1983}\\
\bottomrule
\end{tabular}
\end{table}

The model of the region includes the 51 sources of the 4FGL-DR4 catalogue \citep{BALLET2023} that lie within the ROI, and was built with \texttt{LATSourceModel} \citep{JOHNSON2024}. The spectral shapes of the background point sources were fixed at their catalogue values, while their normalisations were left free. The Galactic diffuse emission was modelled with \texttt{gll\_iem\_v07} \citep{ABDOLLAHI2020}, the same model adopted for 4FGL-DR4 \citep{BALLET2023}, with free normalisation and spectral index, and the isotropic emission with \texttt{iso\_P8R3\_SOURCE\_V3\_v1}, with free normalisation. \src{} was modelled at its radio position with a power law parametrised by the integrated photon flux (\texttt{PowerLaw2} model in the \texttt{Fermitools}), because it is well constrained even when only a few photons are available. The spectral curvature reported in the catalogues was neglected: in the 14-year catalogue it is significant at the $3.1\sigma$ level only \citep[curvature parameter $0.098\pm0.034$;][]{BALLET2023}, and it cannot be constrained over one month or less. 

I extracted the light curves with time bins equal to the Good-Time Intervals (GTI), 3, 6, 12, 24 hours, and adaptive bins \citep{LOTT2012} with the photon index of \src{} free and fixed to the 4FGL-DR4 value, $\Gamma=2.82$ \citep{BALLET2023}. For instance, the daily flux of 2015 October~30 is $(6.7\pm1.9)\times10^{-7}$~\phflux{}, with $\Gamma=2.86\pm0.33$ and $\mathrm{TS}=37.3$, to be compared with $(6.6\pm1.7)\times10^{-7}$~\phflux{} and $\mathrm{TS}=37$ with the index fixed. However, in the bins without detection, the free index often reached the boundaries of its range. Since the flux and the upper limits in the 0.1--100~GeV band depend on $\Gamma$, in these bins they would be determined by the boundary rather than by the data. Therefore, I decided to keep the photon index fixed at the 4FGL-DR4 value, $\Gamma=2.82$ \citep{BALLET2023}. Moreover, having observed that there are no instances of extreme variability in the light curves with GTIs and 3-hour bins, I set them aside and do not consider them in the remainder of this work.

The closest source to \src{} is 4FGL~J0325.3+3332, associated with the BL Lac object 2MASX~J03251760+3332435 ($z=0.128$, $D_{\rm L}=572.3$~Mpc, \citealp{DEMENEZES2020}), which lies $0.65^\circ$ away. The two sources are not resolved at low energies, since the 68\% containment radius of the point-spread function is ${\sim}5^\circ$ at 100~MeV and decreases to $0.8^\circ$ at 1~GeV \citep{ABDOLLAHI2020}: a variation of either source would be absorbed by the other if its flux were fixed. Its normalisation was therefore left free in all fits. Over the whole interval, this source does not contribute significantly to the emission of the region, and in the light curves it was treated as the other background sources, with its catalogue spectral model, a log-parabola, and free normalisation. The model thus contains 54 free parameters: the flux of \src{}, the normalisations of the other 50 point sources, and three parameters of the diffuse emission.

In bins with few events, \texttt{gtlike} occasionally stopped with a numerical error (a parameter set outside its allowed range) after the fit had converged, while computing the TS of the background sources, several of which had their normalisation at the lower bound of zero. This happened in 16 of the 124 6-h bins, 8 of the 62 12-h bins and 2 of the 31 daily bins. For these bins, the final fit was repeated with the \texttt{MINUIT} optimiser and, if needed, with \texttt{NEWMINUIT} starting from the initial model, which recovered 8 bins (5, 2 and 1 in the 6-h, 12-h and daily light curves, respectively). For the remaining 18 bins (11, 6 and 1), I performed the same fit, with the same model and free parameters, with the Python interface of the \texttt{Fermitools} (\texttt{pyLikelihood}), and computed the TS of \src{} only, by removing it from the model and re-optimising all the other free parameters, as done by \texttt{gtlike}. In this way, all the bins of the three light curves were analysed. In a few bins with $\mathrm{TS}\geq9$, the fit returned no uncertainty on the flux, or a relative uncertainty smaller than the Poissonian limit $N_{\rm pred}^{-1/2}$, where $N_{\rm pred}$ is the number of counts predicted for \src{}. These bins are shown without uncertainty in the light curves, and none of them is used in the fluences of Sect.~\ref{sec:icecube}. The data of 2025 September 1 -- November 1 were analysed with the same procedure, for the comparison with the $\gamma$-ray outburst of that period (Sect.~\ref{sec:discussion}).

The whole interval was analysed with the same procedure, but with the ROI centred on 4FGL~J0325.3+3332 ($\alpha_{\rm J2000}=51.339^\circ$, $\delta_{\rm J2000}=+33.538^\circ$), in order to assess the contribution of this source. In this fit, both sources were modelled with the power law, with free flux and photon index fixed at the catalogue values, $\Gamma=2.82$ for \src{} and $\Gamma=2.13$ for 4FGL~J0325.3+3332 (Table~\ref{tab:nu_4fgl}). Over the whole interval, \src{} is detected with $\mathrm{TS} = 57.4$ and a photon flux $F_\gamma = (1.30\pm0.24)\times10^{-7}$~\phflux{}, while no detection was found for 4FGL~J0325.3+3332 ($\mathrm{TS}\approx3$), with a 95\% upper limit of $2.6\times10^{-8}$~\phflux{}, about 20\% of the flux of \src{}. A flare of 4FGL J0325.3+3332 lasting about one day would be diluted over the month, but it is not seen in the light curves either. In the daily light curve obtained with both sources and their indices free, 4FGL J0325.3+3332 has $\mathrm{TS}\simeq0$ on October 29, 30 and 31, when \src{} is active, and the only daily bin in which it reaches $\mathrm{TS}\geq9$ is that of November~2 ($\mathrm{TS}=13.1$), 1.2~d after the neutrino time; for 31 bins, the probability of at least one such excess by chance is between 0.5\% and 4\%, for one and two free parameters, respectively. In the adaptive bins, the source is never detected ($\mathrm{TS}<6$).

\section{Variability time scales}
\label{sec:lat_var}

For two consecutive bins with fluxes $F_0$ and $F_1$ at times $t_0$ and $t_1$, I define the
doubling (or halving) time $\tau_{\rm var}$ through

\begin{equation}
\frac{F_1}{F_0} = 2^{(t_1-t_0)/\tau_{\rm var}}
\quad\Longrightarrow\quad
\tau_{\rm var} = \frac{(t_1-t_0)\ln 2}{\ln\left(F_1/F_0\right)},
\label{eq:tau}
\end{equation}

with $\tau_{\rm var}>0$ for a rise and $\tau_{\rm var}<0$ for a decay, and I compute it only when
$|F_1-F_0| > 3\left(\sigma_0^2+\sigma_1^2\right)^{1/2}$. Because of the finite sampling, $|\tau_{\rm var}|$
is an upper limit to the intrinsic time scale. Causality then limits the size of the emitting
region to

\begin{equation}
r \lesssim \frac{c\,|\tau_{\rm var}|\,\delta}{1+z},
\label{eq:size}
\end{equation}

where $\delta$ is the Doppler factor and $z = 0.063$.

In the LAT light curves of 2015, no pair of adjacent bins with
$\mathrm{TS}\geq9$ satisfies this condition, because of the large uncertainties of the fluxes in
short bins. In the light curve of the \Fermi-LAT Light Curve Repository with 3-day bins
\citep{ABDOLLAHI2023}, the condition is satisfied by 5 of the 139 pairs of adjacent bins with a measured flux, with $|\tau_{\rm var}|=1.2$--2.3~d; for $\delta\simeq17$, the
shortest one gives $r\lesssim5\times10^{16}$~cm ($1.7\times10^{16}$~cm for $\delta=5.7$). For
comparison, the doubling time of $\simeq3$~h measured during the flare of 2013 \citep{PALIYA2015}
gives $r\lesssim5\times10^{15}$~cm for $\delta\simeq17$, consistent with the dissipation radius of
$1.9\times10^{15}$~cm derived from the SED \citep{LAT2009}.

\begin{figure}
\centering
\includegraphics[width=\textwidth]{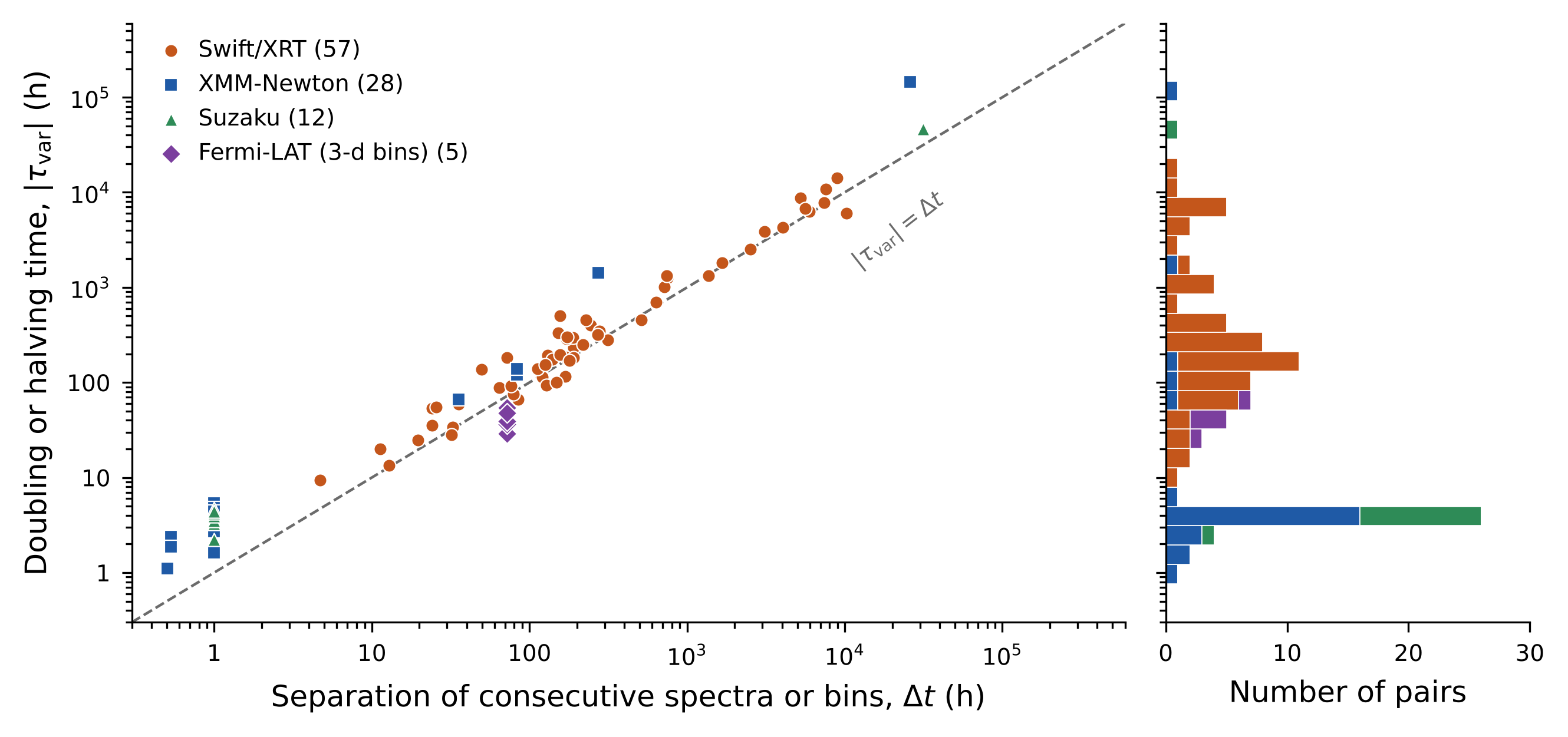}
\caption{\small Doubling or halving times $|\tau_{\rm var}|$ (Eq.~\ref{eq:tau}) versus the separation $\Delta t$ of
consecutive X-ray spectra obtained with the same instrument \citep{FOSCHINI2025}, and of adjacent
3-day bins of the \Fermi-LAT Light Curve Repository \citep{ABDOLLAHI2023}, for the pairs with a
flux variation larger than $3\sigma$; the number of pairs is given in the legend. The dashed line
marks $|\tau_{\rm var}|=\Delta t$, i.e. a variation by a factor of two. Right: distribution of $|\tau_{\rm var}|$, with
the same colours.}
\label{fig:tau}
\end{figure}

Single \textit{Swift} snapshots are too short to show significant variations. I therefore applied
the same method to the 392 X-ray spectra analysed by \citet{FOSCHINI2025}: 181 \textit{Swift}/XRT
observations, and 107, 100 and 4 time-resolved spectra, of about 1~h each, from
\textit{XMM-Newton}, \textit{Suzaku} and \textit{Chandra}, respectively. I compared consecutive
spectra obtained with the same instrument, adopting as flux uncertainty the relative uncertainty of
the normalisation, converted from the 90\% confidence level to $1\sigma$. Of the 388 pairs, 97
satisfy the condition (Fig.~\ref{fig:tau}). The
shortest time scales are found within the long \textit{XMM-Newton} and \textit{Suzaku}
observations, where the 34 pairs separated by less than 2~h have $|\tau_{\rm var}|=1.1$--5.4~h (median
3.9~h), whereas the \textit{Swift} observations, separated by days, give $|\tau_{\rm var}|\geq9.4$~h. As
shown in Fig.~\ref{fig:tau}, $|\tau_{\rm var}|$ is of the order of the separation between the spectra, so
that these values are upper limits to the intrinsic time scales, set by the sampling. For the
spectra fitted with a broken power law, the fluxes of \citet{FOSCHINI2025} are those of a model
with two power laws with the same photon indices, fitted again to the data; they differ typically
by 5--10\%, and up to about 25\%, from the fluxes of the broken power law itself. With the latter
fluxes, 94 pairs satisfy the condition and the results do not change appreciably, except for the
shortest value, $|\tau_{\rm var}|=1.1$~h (\textit{XMM-Newton}, 2015 August 23), whose flux variation drops to
$1.4\sigma$. The shortest time scale that is significant with both fluxes is $|\tau_{\rm var}|\simeq1.6$~h
(\textit{XMM-Newton}, 2018 August 18), which gives $r\lesssim1.7\times10^{14}$~cm, about
$50\,r_{\rm g}$, for $\delta=1$, as appropriate for the corona, which dominates the X-ray emission
in these spectra.

Finally, I searched for variability within the single \textit{Swift}/XRT observations of 2015 and
2025, using the cleaned event files (0.3--10~keV). I corrected each time bin for the fraction of
the PSF falling on the bad columns of the CCD, computed from the position of the source on the
detector in that bin and from a King profile of the PSF; this fraction reaches 48\% in the first
snapshot of 2025 September~21. Within each snapshot, where this fraction is nearly constant, the
light curves extracted from a circle of 20 pixels with bins of 50, 100, 200 and 500~s are
consistent with a constant rate (Poisson likelihood-ratio test, $p\geq0.15$), and so are the
unbinned arrival times (Kolmogorov--Smirnov test, $p\geq0.09$; no change points with Bayesian
blocks, \citealp{SCARGLE2013}, with $p_0=0.01$). The $3\sigma$ upper limits on the fractional
variability amplitude \citep{VAUGHAN2003} with 200~s bins are 10--17\%. To compare different
snapshots of the same observation, separated by 1.4 to 14~h, I used the annulus of
Sect.~\ref{sec:xrt} (4--20 pixels), because at the count rates of 2025 the core of the PSF is
affected by pile-up. In the 12 pairs of consecutive snapshots, the rate
changes by up to 35\%, with significance $\leq2.7\sigma$. The largest change in 2015, on
October~31, about 10~h after the neutrinos, is a decrease by 13\% in 1.6~h, at $2.1\sigma$
($3.0\sigma$ with the whole circle). With the whole circle, differences up to $5\sigma$ appear in
2025, but they vanish when the core is excluded, and are therefore due to pile-up and bad columns.
Thus, no significant X-ray variability is detected on time scales from minutes to hours in either
epoch.

Given the short and sparse snapshots, these tests are sensitive only to large and fast changes: a $3\sigma$ detection would require a doubling time shorter than 0.1--0.5~h within a snapshot (1.3~h in the longest ones), and shorter than about 3--6~h between snapshots separated by one orbit. Variations on the time scales of a few hours found with \textit{XMM-Newton} are therefore not excluded.

\section{\emph{IceCube} neutrino data analysis}
\label{sec:icecube}
I used the public \emph{IceCube} data release for neutrino point-source searches
covering the years 2008--2018 \citep{ICECUBE2021}, which provides, for each
data-taking season, the list of track-like events (arrival time, right ascension
and declination, estimated angular uncertainty $\sigma$, and reconstructed
muon energy proxy $E_{\rm reco}$, rounded to 0.01 dex), together with the
corresponding instrument response functions: the effective area for
$\nu_\mu+\bar\nu_\mu$ charged-current interactions as a function of true
neutrino energy and declination, and the smearing matrices that relate the
true neutrino energy to $E_{\rm reco}$, the point-spread function and $\sigma$
\citep[see also][]{AARTSEN2020}. I used the event lists of the seasons
IC86\_II to IC86\_VII, which cover the period of the search of
\citet{ICECUBE2019}, and the instrument response functions of IC86\_II,
which apply to all these seasons. Unless otherwise stated, the background was
characterised over the same period, from 2012 April 26 to 2017 May 11
(MJD 56043--57884; $T=1841$~d of calendar time).

\citet{ICECUBE2019} searched for the most significant neutrino flare in
the directions of the 1023 sources of the third catalogue of active galactic
nuclei detected by \textit{Fermi}-LAT \citep[3LAC;][]{ACKERMANN2015} with
declination $\delta_{\rm J2000}>-5^\circ$, using an unbinned likelihood with a Gaussian
time profile. The second most significant flare, after that of TXS~0506+056, was found
for 1H~0323+342, with best-fit number of signal events $\hat n_{\rm s}=2.0$,
spectral index $\Gamma_{\rm \nu}=1.7$, centre $\hat T_0=57326.2938$ (2015 October 31,
07:03 UTC), width $\hat T_{\rm W}=1.7\times10^{-3}$~d (147~s), and local
$p$-value $1.0\times10^{-4}$. Once the trials over the 1023 directions are
accounted for with a binomial test, the result of the whole search is not
significant (final $p$-value 0.114 including TXS~0506+056, 0.244 without it).
\citet{FRANCKOWIAK2020} found that the neutrinos arrived during a period of
enhanced $\gamma$-ray activity of 1H~0323+342, with a chance probability of
8\% of finding them at a $\gamma$-ray flux equal to or larger than the observed
one.

The flare is due to two events detected 105.9~s apart, whose properties are
listed in Table~\ref{tab:nu_events}. Both are up-going tracks (zenith angle
$\simeq123^\circ$), i.e. they crossed the Earth, as expected for a source at
$\delta_{\rm J2000}=+34^\circ$. Their angular separation, $1.08^\circ$, corresponds to
$0.98\,\sigma$ of the combined uncertainty
($\sqrt{\sigma_1^2+\sigma_2^2}=1.10^\circ$), so they are consistent with a
common origin. Their inverse-variance weighted mean position is
$\alpha=51.208^\circ$, $\delta_{\rm J2000}=+33.371^\circ$, with
$\sigma=0.43^\circ$ (radius of the 90\% and 99\% containment regions:
$0.93^\circ$ and $1.31^\circ$). 1H~0323+342 lies at $0.81^\circ$ from this
position ($\Delta\chi^2=3.5$ for two degrees of freedom, i.e. on the 83\%
containment contour), while the BL Lac object 4FGL J0325.3+3332 lies at
$0.20^\circ$ ($\Delta\chi^2=0.21$; see Sect.~\ref{sec:icecube:others}).

\begin{table*}
\caption{\small The two \emph{IceCube} events of 2015 October 31. $\sigma$ is the angular
uncertainty given in the data release; $E_{\rm reco}$ is the reconstructed
energy proxy; $\Delta t$ is the time with respect to the centre of the
best-fit flare, $\hat T_0=57326.2938$ \citep{ICECUBE2019}. The distances
from 1H~0323+342 (radio position) and from 4FGL J0325.3+3332 (4FGL-DR4
position) are given in degrees and in units of $\sigma$.}
\label{tab:nu_events}
\centering
\footnotesize
\setlength{\tabcolsep}{2.5pt}
\begin{tabular}{lccccccccc}
\hline\hline
Event & Time (UTC) & $\Delta t$ & RA & Dec & $\sigma$ & $\log(E_{\rm reco}/{\rm GeV})$ & Zenith & \multicolumn{2}{c}{Distance from} \\
 & 2015-10-31 & (s) & (deg) & (deg) & (deg) & & (deg) & 1H~0323+342 & J0325.3+3332 \\
\hline
1 & 07:02:06 & $-57.6$ & 51.750 & 32.626 & 0.99 & 3.45 & 122.7 & $1.63^\circ$ ($1.64\sigma$) & $0.98^\circ$ ($0.99\sigma$) \\
2 & 07:03:52 & $+48.3$ & 51.079 & 33.546 & 0.48 & 3.90 & 123.6 & $0.64^\circ$ ($1.33\sigma$) & $0.22^\circ$ ($0.45\sigma$) \\
\hline
\end{tabular}
\end{table*}

The background is dominated by atmospheric neutrinos. I estimated it from the
data in the declination band $31.0^\circ<\delta_{\rm J2000}<37.4^\circ$ (solid angle
$\Omega=0.580$~sr), assuming it uniform in right ascension and constant in
time. The band contains 32\,493 events in the period considered, corresponding
to $9.27\times10^{-3}$~deg$^{-2}$~d$^{-1}$; of them, 1501 (4.6\%) have
$\log(E_{\rm reco}/{\rm GeV})\geq3.45$, the energy of the softer event
($4.28\times10^{-4}$~deg$^{-2}$~d$^{-1}$), and 142 (0.44\%) have
$\log(E_{\rm reco}/{\rm GeV})\geq3.90$, the energy of the harder one
($4.05\times10^{-5}$~deg$^{-2}$~d$^{-1}$).

Within $1.7^\circ$ from 1H~0323+342, the radius that encloses both events,
155 background events are expected over the whole period, 7.2 of which with
$\log(E_{\rm reco}/{\rm GeV})\geq3.45$; I observe 165 and 8, respectively,
including the two events of October 31. There is therefore no evidence of
time-integrated emission, and the two events are significant only because of
their clustering in time.

For the background rate at the declination of the source, the expected number
of events with $\log(E_{\rm reco}/{\rm GeV})\geq3.45$ within $1.7^\circ$ in a
window of 105.9~s is $\mathcal{N}_{\rm b}=4.8\times10^{-6}$. Since each background event is followed, on
average, by $\mathcal{N}_{\rm b}$ events within 105.9~s, the number of pairs separated by at most 105.9~s
expected over the whole period at the position of 1H~0323+342 is
$(T/105.9\,{\rm s})\,\mathcal{N}_{\rm b}^2=3.4\times10^{-5}$, i.e. $\approx0.035$ when
multiplied by the 1023 directions of the 3LAC sample.

Since the background rate depends on declination, I also estimated the
chance probability empirically, by scrambling the right ascensions of the
events. I selected the 24\,205 events with $\delta_{\rm J2000}>-5^\circ$ and
$\log(E_{\rm reco}/{\rm GeV})\geq3.45$ recorded during the period of the
search, and I counted the pairs of events separated by at most 105.9~s
for which at least one 3LAC-like source lies within $1.7^\circ$ of both events.
As a proxy for the 3LAC sample, I used the 1105 sources of the 4FGL-DR4
catalogue \citep{BALLET2023} classified as active galactic nuclei, with a 3FGL
counterpart and $\delta_{\rm J2000}>-5^\circ$. In the real data, there are two pairs
of events within 105.9~s and $3.4^\circ$ of each other, and only one of them,
the doublet discussed here, satisfies the condition. In 2000 data sets with
scrambled right ascensions, the mean number of such doublets close to a
3LAC-like source is 0.063, and at least one is found in 6.1\% of the cases.
Since the time window and the energy threshold are those of the observed
doublet, this probability should be regarded as a lower limit. This result agrees with the conclusion of \citet{ICECUBE2019} that
the doublet is not statistically significant by itself.

To estimate the probability that each event is of astrophysical origin, I
folded power-law spectra ${\rm d}N_\nu/{\rm d}E\propto E^{-\Gamma_{\rm \nu}}$ with the effective area
at the declination of the source and with the smearing matrices of the
declination band $10^\circ$--$90^\circ$, the finest subdivision provided in the public data release, obtaining the expected distribution
of $E_{\rm reco}$ for a signal, which I compared with the distribution of the
background events in the declination band. The fractions of signal events with
$\log(E_{\rm reco}/{\rm GeV})\geq3.45$ and $\geq3.90$ are 0.49 and 0.26 for
$\Gamma_{\rm \nu}=1.7$, 0.37 and 0.16 for $\Gamma_{\rm \nu}=2.0$, and 0.18 and 0.05 for
$\Gamma_{\rm \nu}=2.5$, to be compared with 0.046 and 0.0044 for the background.
In a window of $\pm0.1$~dex around the energy of each event, the ratio between
the signal and background probability densities is 2.4 for event~1 and 18 for
event~2 ($\Gamma_{\rm \nu}=1.7$; 2.4 and 14 for $\Gamma_{\rm \nu}=2.0$). The spatial term of the
likelihood ratio, i.e. the ratio between the density of a two-dimensional
Gaussian with width $\sigma$ at the observed distance and the uniform
background density $1/\Omega$, is 80 (event~1) and 544 (event~2) for
1H~0323+342, and 190 and 1188 for 4FGL J0325.3+3332. Event~2 is therefore much
more signal-like than event~1, both in energy and in position.

From the smearing matrices, I also derived the distribution of the true
neutrino energy for each event, assuming either the signal spectrum
($\Gamma_{\rm \nu}=1.7$) or a spectrum representative of atmospheric neutrinos
($\Gamma_{\rm \nu}=3.7$) as a prior. The median energies (and 68\% intervals) are
57~TeV (11--415~TeV) and 1.7~TeV (0.5--6.4~TeV) for event~1, and 129~TeV
(38--697~TeV) and 8~TeV (1.6--25~TeV) for event~2, for the signal and
atmospheric hypothesis, respectively.

I describe the neutrino emission of a flare by its time-integrated differential flux, i.e. the
number of muon neutrinos and antineutrinos per unit energy and unit area received over the whole
flare, ${\rm d}N_\nu/{\rm d}E=J_{100}\,(E/100\,{\rm TeV})^{-\Gamma_{\rm \nu}}$, where $J_{100}$, in
TeV$^{-1}$~cm$^{-2}$, is its value at 100~TeV, with the notation of \citet{ICECUBE2018B}. The
expected number of signal events is then
\begin{equation}
\mathcal{N}=\int A_{\rm eff}(E,\delta_{\rm J2000})\,J_{100}\left(\frac{E}{100\,{\rm TeV}}\right)^{-\Gamma_{\rm \nu}}{\rm d}E,
\label{eq:ns}
\end{equation}
where $A_{\rm eff}$ is the effective area at the declination of the source
(bin $34.06^\circ$--$36.87^\circ$). For a given number of signal events $n_{\rm s}$ and spectral
index $\Gamma_{\rm \nu}$, I derived $J_{100}$ by setting $\mathcal{N}=n_{\rm s}$ in
Eq.~(\ref{eq:ns}), and computed the energy
fluence $\int E\,({\rm d}N_\nu/{\rm d}E)\,{\rm d}E$ in the energy range that contains the
central 90\% (5\%--95\%) of the expected signal events. The all-flavour
fluence was obtained by multiplying by three, i.e. assuming a flavour ratio
1:1:1 at Earth \citep[e.g.][]{LEARNED1995}. The results are listed in
Table~\ref{tab:nu_fluence} for the best-fit values of \citet{ICECUBE2019},
for the Poissonian $1\sigma$ interval of $n_{\rm s}=2$ \citep[0.71--4.64;][]{GEHRELS1986},
for a single event, and for three spectral indices.

I validated the procedure on the neutrino flare of TXS~0506+056 in 2014--2015:
for $n_{\rm s}=13$ and $\Gamma_{\rm \nu}=2.1$ I obtain
$E^2J_{100}=1.8\times10^{-4}$~TeV~cm$^{-2}$, compared with the published value
$(2.1^{+0.9}_{-0.7})\times10^{-4}$~TeV~cm$^{-2}$ \citep{ICECUBE2018B}. Using
the adjacent declination bin, or the effective area of IC86\_I, changes the
fluence of 1H~0323+342 by about 6\%. I therefore estimate that the fluences
are accurate to about 20\%, which is negligible with respect to the Poissonian
uncertainty on $n_{\rm s}$.

\begin{table}
\caption{\small Neutrino fluence of the flare of 1H~0323+342 for different numbers
of signal events $n_{\rm s}$ and spectral indices $\Gamma_{\rm \nu}$. $E^2J_{100}$ is
the time-integrated $\nu_\mu+\bar\nu_\mu$ differential flux at 100~TeV multiplied by $E^2$,
in units of $10^{-5}$~TeV~cm$^{-2}$; $\mathcal{F}_\nu$ is the all-flavour energy fluence
in the range that contains 90\% of the expected signal events, in units of
$10^{-4}$~erg~cm$^{-2}$; $\mathcal{F}_\nu/\mathcal{F}_\gamma$ is its ratio to
the 0.1--100~GeV fluence of 2015 October 30--31,
$\mathcal{F}_\gamma=3.2\times10^{-5}$~erg~cm$^{-2}$.}
\label{tab:nu_fluence}
\centering
\small
\setlength{\tabcolsep}{4pt}
\begin{tabular}{cccccc}
\hline\hline
$\Gamma_{\rm \nu}$ & Energy range & $n_{\rm s}$ & $E^2J_{100}$ & $\mathcal{F}_\nu$ & $\mathcal{F}_\nu/\mathcal{F}_\gamma$ \\
 & (TeV) & & & & \\
\hline
1.7 & 3.0--1700 & 0.71 & 1.9 & 6.2 & 19 \\
    &             & 1    & 2.7 & 8.8 & 28 \\
    &             & 2    & 5.5 & 17.6 & 55 \\
    &             & 4.64 & 12.7 & 40.9 & 129 \\[2pt]
2.0 & 1.1--590  & 0.71 & 1.5 & 4.5 & 14 \\
    &             & 1    & 2.1 & 6.3 & 20 \\
    &             & 2    & 4.2 & 12.6 & 40 \\
    &             & 4.64 & 9.7 & 29.2 & 92 \\[2pt]
2.5 & 0.3--92   & 0.71 & 0.46 & 7.2 & 23 \\
    &             & 1    & 0.65 & 10.1 & 32 \\
    &             & 2    & 1.31 & 20.3 & 64 \\
    &             & 4.64 & 3.0 & 47.0 & 148 \\
\hline
\end{tabular}
\end{table}

I compared the neutrino fluence with the $\gamma$-ray fluence measured by
\textit{Fermi}-LAT in the 0.1--100~GeV band with the photon index fixed to
2.82 (Sect.~\ref{sec:lat}; mean photon energy $3.54\times10^{-4}$~erg).
Integrating the daily bins of
2015 October 30 and 31, I obtain
$\mathcal{F}_\gamma=3.2\times10^{-5}$~erg~cm$^{-2}$; integrating the three
12-h bins from October 30, 00:00~UTC to October 31, 12:00~UTC, I obtain
$3.5\times10^{-5}$~erg~cm$^{-2}$. For the best-fit values $\hat n_{\rm s}=2$ and
$\Gamma_{\rm \nu}=1.7$, the all-flavour neutrino fluence exceeds the $\gamma$-ray
fluence by a factor of 55 (19--129 for the $1\sigma$ interval of $n_{\rm s}$;
40 and 64 for $\Gamma_{\rm \nu}=2.0$ and 2.5; Table~\ref{tab:nu_fluence}).

At the luminosity distance of 1H~0323+342 ($D_{\rm L}=269.4$~Mpc; Sect.~\ref{sec:intro}),
the isotropic all-flavour neutrino luminosity would be
$1.0\times10^{50}$~erg~s$^{-1}$ if the energy were emitted over the
best-fit width of the flare (147~s), $3.5\times10^{47}$~erg~s$^{-1}$ over
12~h, and $8.8\times10^{46}$~erg~s$^{-1}$ over two days. For comparison, the
isotropic $\gamma$-ray luminosity was $4.0\times10^{45}$~erg~s$^{-1}$ at the
peak of the flare (October 30, 00:00--12:00~UTC) and
$1.9\times10^{45}$~erg~s$^{-1}$ in the 12-h bin that contains the neutrinos,
the average luminosity from the 4FGL-DR4 catalogue is
$1.5\times10^{44}$~erg~s$^{-1}$, and the Eddington luminosity for a black hole
mass of $2.2\times10^7\,M_\odot$ \citep{FOSCHINI2019} is
$2.8\times10^{45}$~erg~s$^{-1}$.

In hadronic scenarios, both photohadronic and hadronuclear, comparable amounts of energy are transferred to
neutrinos and to $\gamma$ rays and pairs; if the $\gamma$ rays are absorbed in
the source, their energy is reprocessed by electromagnetic cascades and
emerges at lower energies. A neutrino fluence 20--130 times larger than the
$\gamma$-ray one, and a neutrino luminosity of $\sim10^{47}$~erg~s$^{-1}$ or
more, i.e. well above the Eddington luminosity, are therefore very difficult
to reconcile with the observed electromagnetic emission. I conclude that it
is very unlikely that both events originate from 1H~0323+342.

In the rest of this work, I therefore consider only the case in which event~2, the more energetic
one and the closer to the source in units of $\sigma$, is of astrophysical origin, while event~1
belongs to the atmospheric background. The expected number of background events with
$\log(E_{\rm reco}/{\rm GeV})\geq3.90$ within $0.64^\circ$ of 1H~0323+342 in
the two days of the $\gamma$-ray flare is $1.0\times10^{-4}$, and that of
events with $\log(E_{\rm reco}/{\rm GeV})\geq3.45$ within $1.7^\circ$ is
$7.8\times10^{-3}$. These are local, pre-trial values: the trial factor
associated with the number of sources and $\gamma$-ray flares that could have
been considered is large and difficult to quantify, so that the association
of event~2 with the flare cannot be considered significant either.

For $n_{\rm s}=1$, the neutrino fluence is
$\mathcal{F}_\nu=8.8\times10^{-4}$~erg~cm$^{-2}$ ($\Gamma_{\rm \nu}=1.7$), i.e. 28 times
the $\gamma$-ray fluence of the flare (20 and 32 for $\Gamma_{\rm \nu}=2.0$ and 2.5).
However, when a single neutrino is detected from one of many possible sources,
the flux derived from $n_{\rm s}=1$ overestimates the true flux
\citep[Eddington bias;][]{STROTJOHANN2019}: the expected number of events
$\mathcal{N}$ of the source (Eq.~\ref{eq:ns}) can be much smaller than one. If the neutrino and
$\gamma$-ray fluences of 1H~0323+342 were equal during the flare, the expected
number of events would be $\mathcal{N}=0.036$, and the probability of detecting at
least one event 3.5\%; for a fluence ratio of 2 and 4, $\mathcal{N}=0.072$ and 0.14,
and the probability 7.0\% and 13\%, respectively ($\mathcal{N}=0.050$ for a fluence
ratio of 1 and $\Gamma_{\rm \nu}=2.0$). Given the number of $\gamma$-ray flares of
blazars and jetted AGN in the field of view of \emph{IceCube}, the detection of one
neutrino from a source with a neutrino-to-$\gamma$-ray fluence ratio of order
unity is therefore plausible. In this scenario, the energetics is no longer a
problem, but the association remains at the level of a coincidence that
cannot be established statistically.

If the neutrino emission were steady over the period of the search, event~2 would correspond to
an average all-flavour energy flux $F_\nu=5.5\times10^{-12}$~erg~cm$^{-2}$~s$^{-1}$ for
$\Gamma_{\rm \nu}=1.7$, i.e. 0.33 times the average $\gamma$-ray energy flux of
1H~0323+342 in the 4FGL-DR4 catalogue
($F_\gamma=1.69\times10^{-11}$~erg~cm$^{-2}$~s$^{-1}$, 0.1--100~GeV). This ratio is
energetically acceptable, but a single event does not provide evidence of steady emission: over
the same period, 0.096 background events with $\log(E_{\rm reco}/{\rm GeV})\geq3.90$ are expected
within $0.64^\circ$ of the source, so that the probability of at least one such event is 9\%.

\section{Other \texorpdfstring{$\gamma$}{gamma}-ray sources compatible with event 2}
\label{sec:icecube:others}

Table~\ref{tab:nu_4fgl} lists the 4FGL-DR4 sources within about $4^\circ$ of event~2. Besides
1H~0323+342, the only source within $4\sigma$ of event~2 is the BL Lac object 4FGL J0325.3+3332,
associated with 2MASX~J03251760+3332435 at $z=0.128$ \citep{DEMENEZES2020}, which lies at
$0.45\sigma$ from it; all the other sources are at more than $4\sigma$. For two-dimensional
Gaussian uncertainties, the position of event~2 favours the BL Lac object over 1H~0323+342 by a
likelihood ratio of 2.2. 4FGL J0325.3+3332 has no counterpart in the 3FGL catalogue, and therefore
it was not among the directions tested by \citet{ICECUBE2019}.

\begin{table*}
\caption{\small 4FGL-DR4 sources within about $4^\circ$ of event~2. $d_2$ is the distance from
event~2, in degrees and in units of its angular uncertainty $\sigma_2=0.48^\circ$; $F_\gamma$ is
the 0.1--100~GeV energy flux, in units of $10^{-12}$~erg~cm$^{-2}$~s$^{-1}$, and $\Gamma$ the
power-law photon index from the catalogue; $\sqrt{\rm TS}_{2015}$ is the square root of the test
statistic in the yearly bin from 2015 August 2 to 2016 August 2, which contains event~2.
Distances are computed from the 4FGL-DR4 positions.}
\label{tab:nu_4fgl}
\centering
\footnotesize
\setlength{\tabcolsep}{3pt}
\begin{tabular}{llccccc}
\hline\hline
4FGL name & Class, association & $d_2$ (deg) & $d_2/\sigma_2$ & $F_\gamma$ & $\Gamma$ & $\sqrt{\rm TS}_{2015}$ \\
\hline
J0325.3+3332  & bll, 2MASX J03251760+3332435 & 0.22 & 0.5 & 0.84 & 2.13 & 0.0 \\
J0324.8+3412  & nlsy1, 1H 0323+342         & 0.66 & 1.4 & 16.9 & 2.82 & 6.4 \\
J0328.9+3514  & bcu, B2 0326+34            & 1.95 & 4.1 & 3.5  & 2.64 & 3.5 \\
J0336.4+3224  & fsrq, NRAO 140             & 2.78 & 5.8 & 10.6 & 2.78 & 8.5 \\
J0312.9+3614  & bll, V Zw 326              & 3.56 & 7.4 & 4.6  & 1.87 & 4.1 \\
J0341.9+3153c & unassociated               & 4.06 & 8.5 & 4.8  & 2.40 & 4.0 \\
\hline
\end{tabular}
\end{table*}

However, 4FGL J0325.3+3332 is a faint $\gamma$-ray source
($F_\gamma=8.4\times10^{-13}$~erg~cm$^{-2}$~s$^{-1}$, i.e. 20 times fainter
than 1H~0323+342), and it was not active at the time of event~2: in the 4FGL-DR4 catalogue, its
yearly bin containing 2015 October 31 has ${\rm TS}=0$, a value reached in
only one other year of its history, and the analysis of the month centred on
event~2, with both sources included in the model and with either fixed or
free photon index, yields only upper limits ($2.6\times10^{-8}$~ph~cm$^{-2}$~s$^{-1}$
at 95\% confidence over the month; Sect.~\ref{sec:lat}).
At $z=0.128$ ($D_{\rm L}=572.3$~Mpc), a single neutrino emitted in one day would
imply an isotropic all-flavour luminosity of $4.0\times10^{47}$~erg~s$^{-1}$,
$1.2\times10^4$ times the average $\gamma$-ray luminosity of the source
($3.3\times10^{43}$~erg~s$^{-1}$). Even accounting for the Eddington bias as
in Sect.~\ref{sec:icecube} ($\mathcal{N}=0.036$--0.14), the neutrino
luminosity would exceed the average $\gamma$-ray luminosity by a factor of
440--1700. Moreover, BL Lac objects lack the dense external photon fields
that could provide targets for photohadronic interactions and absorb the
accompanying $\gamma$ rays. In the steady scenario, one event over the period
of the search would correspond to a neutrino energy flux 6.6 times the average
$\gamma$-ray flux of the source. I therefore consider 4FGL J0325.3+3332 an
unlikely counterpart, despite its better positional agreement.

\section{Discussion}
\label{sec:discussion}

\begin{figure}
\centering
\includegraphics[width=\textwidth,height=0.9\textheight,keepaspectratio]{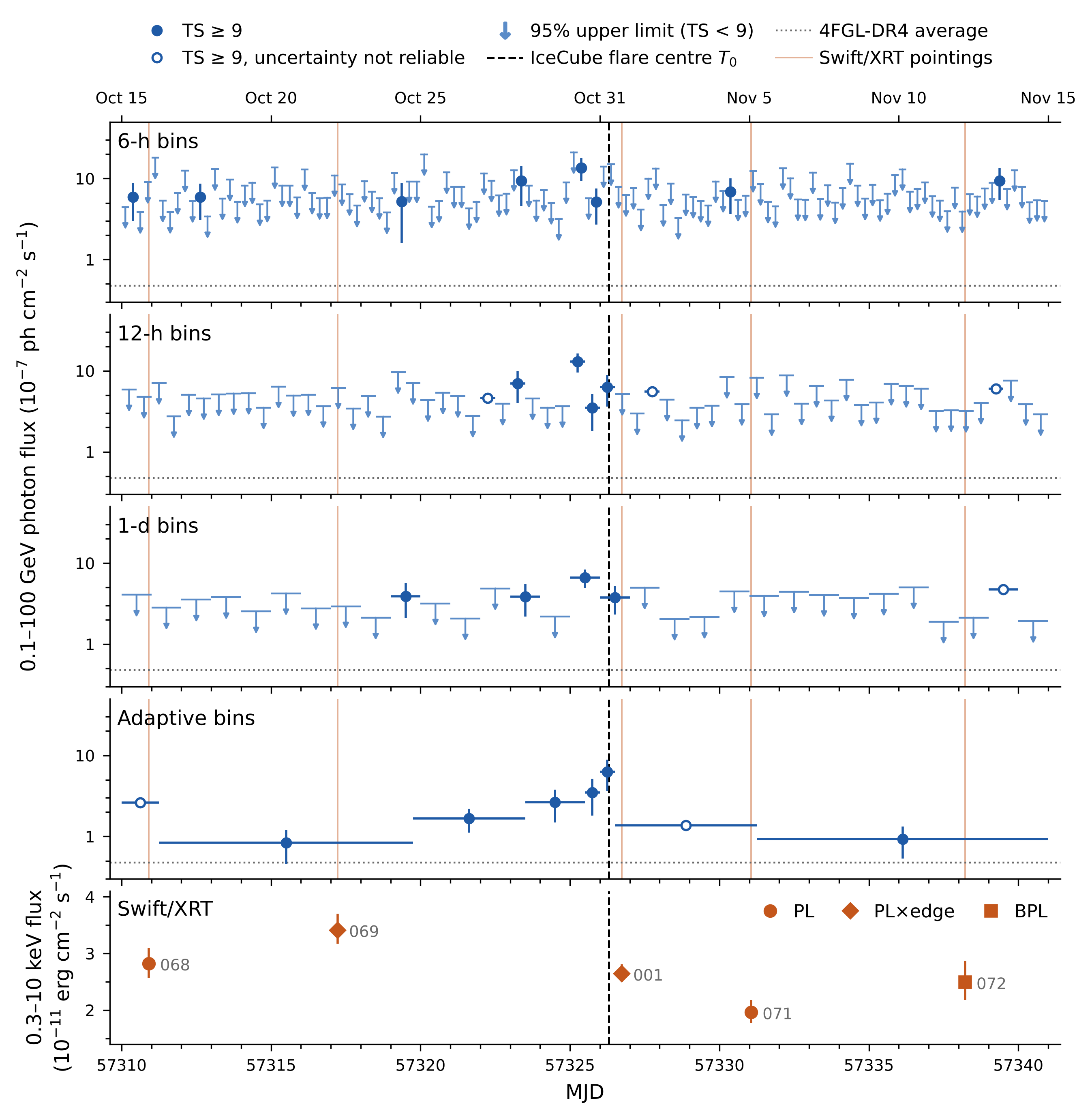}
\caption{\small Light curves of 1H~0323+342 in 2015 October--November. From top to
bottom: \textit{Fermi}-LAT photon flux (0.1--100 GeV, photon index fixed at
$\Gamma=2.82$) in bins of 6~h, 12~h, 1~d and with adaptive bins, and
\textit{Swift}/XRT 0.3--10 keV flux corrected for the Galactic absorption.
LAT: filled circles, $\mathrm{TS}\geq9$, with $1\sigma$ uncertainties; open
circles, $\mathrm{TS}\geq9$, for which the fit did not provide a reliable
uncertainty; arrows, 95\% upper limits for $\mathrm{TS}<9$; the horizontal bars
give the width of the bins. The dotted line is the average flux in the 4FGL-DR4
catalogue, converted from the energy flux with $\Gamma=2.82$. XRT: uncertainties
at the 90\% confidence level; the symbols indicate the adopted spectral model
(PL, PL$\times$edge, BPL; Table~\ref{tab:xrt_fits}) and the labels the last
three digits of the ObsID. The dashed vertical line marks the centre $T_0$ of
the \emph{IceCube} neutrino flare (event~2 arrived 48~s later), and the thin vertical lines the times of the
\textit{Swift}/XRT observations.}
\label{fig:mwlc}
\end{figure}

The two events of 2015 October 31 are consistent with a common origin, but
their clustering in time is not statistically significant \citep[final $p$-value 0.11--0.24;][]{ICECUBE2019},
and attributing both of them to 1H~0323+342 would require a neutrino fluence 20--130 times larger
than the $\gamma$-ray fluence of the contemporaneous flare and a neutrino luminosity well above the
Eddington luminosity (Sect.~\ref{sec:icecube}). The most plausible scenario consistent with the
data is that only event~2 is of astrophysical origin, and the discussion below refers to this
event only. For a single event, the Eddington bias allows a neutrino-to-$\gamma$-ray fluence ratio
of order unity, and 1H~0323+342, which was flaring in $\gamma$ rays at the time, is a more
plausible counterpart than the $\gamma$-ray quiet BL Lac object 4FGL J0325.3+3332, although the
association cannot be established statistically (Sect.~\ref{sec:disc:chance}).

Figure~\ref{fig:mwlc} summarises the behaviour of 1H~0323+342 in the month
around event~2. At $\gamma$ rays, the source was below the
detection threshold in most of the 6- and 12-h bins, with upper limits of
$\sim$(2--20)$\times10^{-7}$~ph~cm$^{-2}$~s$^{-1}$, well above the average flux of
the 4FGL-DR4 catalogue, $4.8\times10^{-8}$~ph~cm$^{-2}$~s$^{-1}$. The light curves
show an increase of the flux in the days before event~2, particularly the adaptive one. The daily
flux reached its maximum on 2015 October 30,
$(6.6\pm1.7)\times10^{-7}$~ph~cm$^{-2}$~s$^{-1}$ (TS~$=37$), about 14 times the
catalogue average, and the highest 12-h flux,
$(1.3\pm0.3)\times10^{-6}$~ph~cm$^{-2}$~s$^{-1}$ (TS~$=42$), was reached on the
same day between 00:00 and 12:00 UTC. With adaptive bins, the flux increased
from October 24 to the bin of October 31, 00:00--12:00 UTC, which contains
event~2, and then decreased. A further episode of similar amplitude was
detected on November 13 (daily TS~$=14$). Event~2 (2015
October 31, 07:03:52 UTC) arrived about one day after the daily and 12-h maximum, in agreement with
\citet{FRANCKOWIAK2020}, who found the neutrino in the time bin adjacent to
the peak of a mild $\gamma$-ray excess. Over the whole month, the $\gamma$-ray emission is
associated with 1H~0323+342, while the nearby BL~Lac object 4FGL J0325.3+3332 is not detected
(Sect.~\ref{sec:lat}). This activity was modest compared
with other episodes of the source: for example, in 2025 September the daily
flux reached $(0.9\pm0.2)\times10^{-6}$~ph~cm$^{-2}$~s$^{-1}$
\citep{LONGO2025}.

In X-rays, the 0.3--10 keV flux varied by less than a factor of two, between
2.0 and $3.4\times10^{-11}$~erg~cm$^{-2}$~s$^{-1}$, well below the
$8.3\times10^{-11}$~erg~cm$^{-2}$~s$^{-1}$ measured on 2025 September 21, during the $\gamma$-ray flare of that month, which
is the highest flux among
the 181 \textit{Swift} observations analysed by \citet{FOSCHINI2025}. The highest X-ray flux of the 2015
data set was observed on October 22, one week before the $\gamma$-ray
maximum, together with the softest continuum ($\Gamma=2.17$) and the deepest
edge ($\tau\simeq1$). The \textit{Swift} observation closest to event~2 started about 10~h later and still required
the edge, with a
harder continuum ($\Gamma=1.82$). On November 5, the spectrum was a hard power
law ($\Gamma=1.71$) at the lowest flux, without significant absorption, while
on November 12 a hard component emerged above $\sim1.2$~keV, although an edge
at the same energy as in the previous observations describes the data almost
equally well (Sect.~\ref{sec:xrt}).

At first sight, the X-ray and $\gamma$-ray light curves seem difficult to
reconcile: the X-ray spectrum was bright, soft and absorbed before
event~2, and fainter and harder afterwards, as expected from an increasing
contribution of inverse-Compton emission from the jet
\citep{FOSCHINI2009,FOSCHINI2012,ROSA2025}, whereas the $\gamma$-ray flux,
which should be produced in the same region, peaked before event~2 and
then declined (Fig.~\ref{fig:mwlc}). The apparent inconsistency disappears
when the X-ray continuum, with the edge removed, is split into a soft
(0.3--2 keV) and a hard (2--10 keV) band (Table~\ref{tab:xbands}). The soft
flux changed by a factor of about three, from $2.3\times10^{-11}$ on
October 22 to $0.8\times10^{-11}$~erg~cm$^{-2}$~s$^{-1}$ on November 5,
whereas the hard flux remained between 1.1 and
$1.5\times10^{-11}$~erg~cm$^{-2}$~s$^{-1}$. The hardening of the spectrum
after event~2 is therefore due to the fading of the soft component,
dominated by the corona, and not to a brightening of the jet. The hard flux,
to which the jet contributes most, reached its maximum on October 31, about
one day after the $\gamma$-ray peak, and its minimum on November 5, when the
$\gamma$-ray flux had decreased, in qualitative agreement with the
$\gamma$-ray light curve, although the differences are comparable with the
uncertainties. A weak X-ray response is expected: in external Compton models,
the X-ray emission of the jet is produced by low-energy electrons with long
cooling times, while the LAT photons are produced by high-energy electrons
that cool rapidly, so that the X-ray jet component varies less, and more
slowly, than the $\gamma$-ray flux. Indeed, X-ray and optical flares without
$\gamma$-ray counterparts have already been observed in this source
\citep{PALIYA2014} and in other jetted NLS1s \citep{SHAO2025}.

\begin{table}
\caption{\small Observer-frame fluxes of the \textit{Swift}/XRT continua in the
soft (0.3--2 keV, $F_{{\rm X},\,0.3-2}$), hard (2--10 keV, $F_{{\rm X},\,2-10}$) and total
(0.3--10 keV, $F_{\rm X}$) bands, computed from the adopted models
with the edge removed and corrected for the Galactic absorption, in units of
$10^{-11}$~erg~cm$^{-2}$~s$^{-1}$.}
\label{tab:xbands}
\centering
\small
\begin{tabular}{lcccc}
\hline\hline
ObsID & Date & $F_{{\rm X},\,0.3-2}$ & $F_{{\rm X},\,2-10}$ & $F_{\rm X}$ \\
\hline
00036533068 & 2015-10-15 & 1.47 & 1.34 & 2.81 \\
00036533069 & 2015-10-22 & 2.26 & 1.42 & 3.69 \\
00034137001 & 2015-10-31 & 1.28 & 1.49 & 2.77 \\
00036533071 & 2015-11-05 & 0.81 & 1.14 & 1.95 \\
00036533072 & 2015-11-12 & 1.18 & 1.32 & 2.50 \\
\hline
\end{tabular}
\end{table}

The optical depth of the edge follows the soft flux: the deepest edge was
observed with the highest soft flux (October 22), and no significant edge
with the lowest one (November 5). The same holds for the UV emission of the disc, which varied
together with the soft X-rays and was also highest on October 22 and lowest on November 5
(Sect.~\ref{sec:uvot}). This suggests that the absorber is linked
to the state of the accretion flow, for example a radiatively driven wind
launched when the disc and the corona were brighter, rather than to the
activity of the jet, although the relation is not one-to-one (see the comparison with 2025
below). The X-ray and $\gamma$-ray behaviours can thus coexist:
the variability of the soft X-rays and of the absorber traces the disc,
the corona and the wind, while the $\gamma$ rays and, to a lesser extent,
the hard X-rays trace the jet.

Combining the present results with those of \citet{FOSCHINI2025}, in which
the \textit{Swift} spectra of 2015 October 8 and November 19 do not require
an edge, the absorber appeared within one week before October 22 and was
detected for at least 9 days (October 22--31), possibly up to 21 days if the
marginal edge of November 12 is included; on November 5, \citet{FOSCHINI2025}
found an edge at a different energy (2.5~keV), which is not confirmed by the
present analysis. The sparse sampling cannot exclude variations on shorter time
scales, such as the appearance and disappearance of the edges within hours
observed with \textit{XMM-Newton} \citep{FOSCHINI2025}.

The threshold energy of the edge, $E_{\rm c}=1.06\pm0.05$~keV in the rest
frame, does not coincide with the K-shell thresholds of O\,\textsc{vii} and
O\,\textsc{viii}, and edges fixed at these energies are not required by the
data (Sect.~\ref{sec:xrt}). Two interpretations are possible. The
first is absorption by gas at rest, or slowly outflowing, with ions whose
thresholds fall near 1~keV, such as Fe L-shell ions \citep{FOSCHINI2025}. The second is absorption by
O\,\textsc{vii} or O\,\textsc{viii} in a fast outflow. For gas moving along
the line of sight with velocity $\beta c$, the threshold is shifted to
$E_{\rm c}=E_{0}\left[(1+\beta)/(1-\beta)\right]^{1/2}$, which gives
$\beta\simeq0.19$ (0.15--0.24) for O\,\textsc{viii} ($E_{0}=0.871$~keV) and
$\beta\simeq0.35$ (0.30--0.39) for O\,\textsc{vii} ($E_{0}=0.739$~keV). These
values fall in the range typical of UFOs, $\beta\simeq0.1$--0.3
\citep{PERETTI2023}, and are similar to those inferred by \citet{LEIGHLY1997}
for the features near 1~keV observed in other NLS1s, when modelled as edges.
In this case, the absorber would be a fast wind, much faster than the warm
absorbers detected with \textit{XMM-Newton}, which have velocities of about
850~km~s$^{-1}$ \citep{MEHDIPOUR2019,FOSCHINI2025}, and than the ionised gas of the NLR, where the
[O\,\textsc{iii}]\,$\lambda5007$ line shows a blue wing with FWHM~$=1200\pm340$~km~s$^{-1}$,
shifted by $-120\pm570$~km~s$^{-1}$ with respect to the core of the line \citep{BERTON2016}.

The distance $R$ of the slow absorbers from the black hole can be constrained as in
\citet{BLUSTIN2005}. If the gas escapes from the system, $R$ is larger than the escape radius,
$R_{\rm esc}=2GM/v^{2}$. For the mean velocity of the two components detected by
\citet{MEHDIPOUR2019}, $v\simeq855$~km~s$^{-1}$, and $M\simeq2.2\times10^{7}\,M_{\odot}$
\citep{FOSCHINI2019}, $R\gtrsim8\times10^{17}$~cm (0.26~pc, i.e. $2.5\times10^{5}\,r_{\rm g}$),
well beyond the BLR, which is at about 15 light days ($\simeq4\times10^{16}$~cm; \citealp{WANG2016}),
and at the distances of the torus, where \citet{BLUSTIN2005} placed the origin of most warm
absorbers. If the X-ray absorber moved instead with the velocity of the blue wing of
[O\,\textsc{iii}], 120~km~s$^{-1}$ \citep{BERTON2016}, it would be at $R\gtrsim4\times10^{19}$~cm
(13~pc), i.e. in the NLR, although this velocity is consistent with zero within its uncertainty. Both values satisfy the condition, adopted by
\citet{BLUSTIN2005}, that the thickness of the absorber does not exceed its distance. The size
derived from the variability of the edges, $r\lesssim10^{14}$~cm \citep{FOSCHINI2025}, gives
$r/R\lesssim10^{-4}$ and $\lesssim3\times10^{-6}$, respectively. Moreover, since
$N_{\rm H}\simeq n\,\Delta r$ and $\xi=L_{\rm ion}/(nR^{2})$, where $n$ is the density, $\Delta r$
the thickness and $L_{\rm ion}$ the ionising (1--1000~Ryd) luminosity, the condition $\Delta r/R\leq1$
implies $R\leq L_{\rm ion}/(\xi N_{\rm H})$. For the high-ionisation component of
\citet{MEHDIPOUR2019} ($\log\xi=2.17$, with $\xi$ in erg~cm~s$^{-1}$, and $N_{\rm H}=9\times10^{20}$~cm$^{-2}$) and the ionising
luminosity derived from UVOT and XRT, $L_{\rm ion}\simeq(6$--$12)\times10^{44}$~erg~s$^{-1}$
(Sect.~\ref{sec:uvot}), this gives $R\lesssim(5$--$9)\times10^{21}$~cm, i.e. 1.5--3~kpc, much larger
than both lower limits; at the escape radius, $\Delta r/R\simeq10^{-4}$ and $\simeq10^{-2}$,
respectively. If instead the absorber is a fast wind, its
escape radius is much smaller, of the order of tens of $r_{\rm g}$ (see below).

If the edge is due to O\,\textsc{viii} or O\,\textsc{vii} in a fast outflow,
its optical depth can be used to estimate, at least as an order of magnitude,
the mass outflow rate and the kinetic power of the wind. The column density
of the absorbing ion is $N_{\rm ion}=\tau/\sigma_{\rm th}$, where
$\sigma_{\rm th}$ is the photoionisation cross-section at threshold,
$0.99\times10^{-19}$~cm$^{2}$ for O\,\textsc{viii} and
$2.42\times10^{-19}$~cm$^{2}$ for O\,\textsc{vii} \citep{VERNER1996}. With
the oxygen abundance adopted in the fits, $\mathrm{O/H}=4.90\times10^{-4}$
\citep{WILMS2000}, and a fraction $f_{\rm ion}\leq1$ of oxygen in the
absorbing ionisation stage, the equivalent hydrogen column is
$N_{\rm H}=N_{\rm ion}/(f_{\rm ion}\,\mathrm{O/H})$. For the optical depths
measured on October 31 and October 22 ($\tau=0.56$ and 0.99), I obtain
$N_{\rm H}\gtrsim(1.2$--$2.0)\times10^{22}$~cm$^{-2}$ for O\,\textsc{viii}
and $N_{\rm H}\gtrsim(0.5$--$0.8)\times10^{22}$~cm$^{-2}$ for
O\,\textsc{vii}. These are lower limits, since $f_{\rm ion}<1$, and are at
least one order of magnitude larger than the columns of the slow warm
absorbers detected with \textit{XMM-Newton}, about $10^{21}$~cm$^{-2}$
\citep{MEHDIPOUR2019,FOSCHINI2025}. The ionisation of the warm absorber measured by
\citet{MEHDIPOUR2019} gives an indication of $f_{\rm ion}$. Their high-ionisation component
($\log\xi=2.17$) has the ionisation typical of the warm absorbers that show
O\,\textsc{vii} and O\,\textsc{viii} edges, in which these two ions contain a large fraction of the
oxygen, so that $f_{\rm ion}$ is not much smaller than unity, whereas in the low-ionisation
component ($\log\xi=0.15$) oxygen is in lower ionisation stages and does not contribute to these
edges. Even with $f_{\rm ion}=1$, the column of the high-ionisation component,
$9\times10^{20}$~cm$^{-2}$, would give optical depths of 0.04 for O\,\textsc{viii} and 0.11 for
O\,\textsc{vii}, i.e. 5--20 times smaller than those measured in 2015 October. If the absorber had a
similar ionisation, the lower limits above would therefore be close to the actual columns; values
of $f_{\rm ion}\ll1$ would require gas much more ionised than the warm absorber, with most of the
oxygen fully stripped.

For a wind with velocity $v=\beta c$, launched at a distance $R$ from the
black hole and covering a fraction $C_{\rm f}$ of the sky as seen from the
source, the mass outflow rate and the kinetic power are
\begin{equation}
\dot{M}_{\rm out}\simeq4\pi\,R\,N_{\rm H}\,\mu m_{\rm p}\,v\,C_{\rm f},
\qquad
\dot{E}_{\rm K}=(\Gamma_{\rm w}-1)\,\dot{M}_{\rm out}c^{2}\simeq\frac{1}{2}\dot{M}_{\rm out}v^{2},
\label{eq:wind}
\end{equation}
where $\mu\simeq1.4$ is the mass per hydrogen nucleus in units of the proton
mass $m_{\rm p}$ and $\Gamma_{\rm w}$ is the Lorentz factor of the wind. For
O\,\textsc{viii} ($\beta\simeq0.19$), this gives
\begin{equation}
\dot{E}_{\rm K}\simeq1.1\times10^{42}\left(\frac{C_{\rm f}}{0.4}\right)
\left(\frac{N_{\rm H}}{10^{22}\,{\rm cm^{-2}}}\right)
\left(\frac{R}{10^{14}\,{\rm cm}}\right)
\left(\frac{\beta}{0.19}\right)^{3}~{\rm erg~s^{-1}},
\label{eq:ekin}
\end{equation}
where I adopted $C_{\rm f}\simeq0.4$, since fast winds are detected in about
40\% of nearby AGN \citep[][and references therein]{INOUE2022}. The distance
is the most uncertain parameter. A lower limit is the escape radius for the
observed velocity, $R_{\rm esc}=2GM/v^{2}=2r_{\rm g}/\beta^{2}$, which for
$M\simeq2.2\times10^{7}\,M_{\odot}$ \citep{FOSCHINI2019} is about $53\,r_{\rm g}$
($1.7\times10^{14}$~cm) for O\,\textsc{viii} and $17\,r_{\rm g}$
($5.4\times10^{13}$~cm) for O\,\textsc{vii}. At these distances, I obtain
$\dot{M}_{\rm out}\simeq(0.5$--$4)\times10^{-3}\,M_{\odot}$~yr$^{-1}$, i.e. 0.4--3\% of the
accretion rate for a radiative efficiency of 0.1 and the disc luminosity measured in 2015,
$L_{\rm disc}\simeq7\times10^{44}$~erg~s$^{-1}$ (Sect.~\ref{sec:uvot}), and
$\dot{E}_{\rm K}\simeq(2$--$4)\times10^{42}$~erg~s$^{-1}$, i.e. 0.3--0.6\% of $L_{\rm disc}$ and
$\sim10^{-3}$ of the Eddington luminosity, for both ions. Since $\dot{E}_{\rm K}$ grows linearly with
$R$ (Eq.~\ref{eq:ekin}), the energy budget limits the distance at which the wind can be launched: the
kinetic power equals the disc luminosity at $R\simeq(1$--$5)\times10^{16}$~cm, i.e.
$(4$--$16)\times10^{3}\,r_{\rm g}$, comparable to the radius of the BLR, where the outflow rate would be
1.5--5 times the accretion rate. A fast wind with the column density derived from the edge cannot
therefore be located at the distance of the slow warm absorbers, $R\gtrsim8\times10^{17}$~cm, where
its kinetic power would exceed the Eddington luminosity by a factor of 4--17. Over the 9--21 days in
which the absorber was detected, the kinetic energy released would be of the order of
$10^{48}$--$10^{49}$~erg near the escape radius, and up to $\sim10^{51}$~erg at the limit set by the
disc luminosity.

To compare these values with the power of the jet, I used the relations of
\citet{FOSCHINI2024}, based on the conical jet model of \citet{BK1979}, with the median flux
densities of \src{} at 15~GHz, 0.31~Jy over 16 VLBA epochs between 2010 and 2019 in the MOJAVE
database \citep{LISTER2018}, and at 37~GHz, 0.45~Jy over 22 observations performed at Mets\"ahovi
between 2012 and 2015 (0.55~Jy for the 14 detections; \citealp{LAHTEENMAKI2017}). With the
parameters of the parsec-scale jet ($\delta=5.7$, $\Gamma_{\rm L}\simeq10$, $\theta\simeq9^{\circ}$), the
total power of the jet is $(6$--$9)\times10^{43}$~erg~s$^{-1}$; with those of the $\gamma$-ray
emitting region ($\delta\simeq17$, $\Gamma_{\rm L}=12$, $\theta=3^{\circ}$), it is
$(1.5$--$2.3)\times10^{43}$~erg~s$^{-1}$, and with the average correction factor of
\citet{FOSCHINI2024} it is $(3$--$4)\times10^{43}$~erg~s$^{-1}$, where the lower and upper values
refer to the flux densities at 15 and 37~GHz, respectively. About 7/8 of these powers are in
kinetic form. They agree with the
previous estimate of $2.5\times10^{43}$~erg~s$^{-1}$ \citep{FOSCHINI2015}, and are lower than those
derived from the modelling of the SED, $10^{44}$--$10^{45}$~erg~s$^{-1}$, dominated by protons
\citep{LAT2009,PALIYA2014}. The power radiated at $\gamma$ rays, $(\Gamma_{\rm L}^{2}/\delta^{4})L_{\gamma}$
\citep{FOSCHINI2024}, is $2.4\times10^{41}$~erg~s$^{-1}$ on average and
$(3$--$7)\times10^{42}$~erg~s$^{-1}$ during the flare of 2015 for $\delta\simeq17$, i.e. 13--43\%
of the total power, whereas for $\delta=5.7$ it would be $(2$--$4)\times10^{44}$~erg~s$^{-1}$
during the flare, larger than the total power of the jet: this supports the higher Doppler factor
for the $\gamma$-ray emitting region. The kinetic power of the wind therefore ranges from a few to
about 30 per cent of that of the jet, if the wind is launched near the escape radius, to 8--45 times
it, at the limit set by the disc luminosity.

The fraction of the mechanical power of a wind that is converted into $\gamma$ rays is uncertain.
For hadronic emission, $L_{\gamma}\approx\frac{1}{3}\eta_{p}f_{pp}\dot{E}_{\rm K}$, where
$\eta_{p}$ is the fraction of the shock energy given to relativistic protons, $f_{pp}\leq1$ is the
fraction of their energy lost in $pp$ collisions, and about one third of this energy goes into
neutral pions \citep{KELNER2006}. With the value of supernova remnants, $\eta_{p}\simeq0.1$, also
adopted in the models of the extragalactic $\gamma$-ray background from AGN winds
\citep{LAMASTRA2017}, $L_{\gamma}/\dot{E}_{\rm K}\lesssim0.03$. A stacking analysis of the LAT data
of 11 nearby radio-quiet AGN with UFOs gave $L_{\gamma}/\dot{E}_{\rm K}=(4.0^{+2.3}_{-2.0})\times10^{-4}$
\citep{AJELLO2021}, which corresponds to $f_{pp}\sim0.01$ for $\eta_{p}\simeq0.1$; however, a
single source, NGC~4151, contributes a test statistic of 21.2 out of 30.1 to the stacked signal, and
the kinetic powers of the winds are uncertain by one to three orders of magnitude. At the opposite
end, if the $\gamma$ rays of NGC~1068 are produced by the AGN-driven outflow observed in its
circumnuclear molecular disc, with a kinetic power of $(0.5$--$1.5)\times10^{42}$~erg~s$^{-1}$, their
luminosity, $1.4\times10^{41}$~erg~s$^{-1}$ for the distance of 14.4~Mpc adopted by
\citet{LAMASTRA2016}, is 10--30\% of the kinetic power; to reproduce the observed spectrum, the
outflow requires $\eta_{p}\geq0.3$ and $f_{pp}\geq0.5$, whereas the standard efficiencies of
supernova remnants underpredict it by factors of 2--10 \citep{LAMASTRA2016}. For the wind of \src{},
an efficiency $\lesssim0.03$ gives $L_{\gamma}\lesssim10^{41}$~erg~s$^{-1}$ if the wind is launched
near the escape radius, and $\lesssim2\times10^{43}$~erg~s$^{-1}$ at the limit set by the disc
luminosity, i.e. $\lesssim14\%$ of the average $\gamma$-ray luminosity of the source,
$1.5\times10^{44}$~erg~s$^{-1}$ (Sect.~\ref{sec:icecube}). Even with the extreme efficiencies of
NGC~1068, the $\gamma$-ray luminosity of the wind, up to $\sim2\times10^{44}$~erg~s$^{-1}$, would be
comparable to the average luminosity of the source, but only 5--11\% of that of the flare of 2015.
During the flare, the $\gamma$-ray emission is therefore dominated by the jet, as also indicated by
its variability on time scales of hours.

If the absorber is a fast wind originating in the
accretion disc, it could interact with the BLR clouds and with the torus,
providing both the shocks needed to accelerate protons and the dense targets
for $pp$ interactions, as in the scenarios of \citet{INOUE2022} and
\citet{MA2025}. In these models, the $\gamma$ rays produced together with the
neutrinos are largely absorbed by the radiation field of the AGN
\citep{INOUE2022,PERETTI2023}, so that the modest $\gamma$-ray activity
observed in 2015 does not contradict a wind origin of the neutrino. I note
that the $\gamma$-ray spectrum measured by \citet{FRANCKOWIAK2020} over about
four months around the neutrino was steeper than the average one
(spectral index $3.25\pm0.47$ versus $2.77\pm0.04$, for a log-parabola model), as
expected in case of absorption, although the uncertainty is large.

For $pp$ interactions, about half of the energy lost by the protons is
carried away by neutrinos, so that the neutrino luminosity of the wind would
be $L_{\nu}\simeq\frac{1}{2}f_{pp}\,\eta_{p}\,\dot{E}_{\rm K}$, with $\eta_{p}$ and $f_{pp}$
defined as above. For $\eta_{p}\simeq0.1$, typical of diffusive shock acceleration,
this gives $L_{\nu}\lesssim(1$--$2)\times10^{41}f_{pp}$~erg~s$^{-1}$ for a wind
launched near the escape radius, and up to $\sim3.5\times10^{43}f_{pp}$~erg~s$^{-1}$
for a kinetic power equal to the disc luminosity.
Over the whole absorption episode (up to 21 days), these luminosities
correspond, at the distance of 1H~0323+342, to all-flavour energy fluences of
$\lesssim4\times10^{-8}f_{pp}$ and $\lesssim7\times10^{-6}f_{pp}$~erg~cm$^{-2}$,
respectively. Since one event corresponds to
$8.8\times10^{-4}$~erg~cm$^{-2}$ ($\Gamma_{\rm \nu}=1.7$; Table~\ref{tab:nu_fluence}),
the expected number of events from the wind is
$\mathcal{N}\lesssim5\times10^{-5}f_{pp}$ and $\mathcal{N}\lesssim8\times10^{-3}f_{pp}$ in the
two cases. These are upper limits also because $L_{\nu}$ includes the neutrinos of all energies,
whereas the fluence of one event refers to the range 3--1700~TeV. Even in the most favourable case, this is about five times
below the value $\mathcal{N}\simeq0.04$ that makes the detection of a
single neutrino plausible once the Eddington bias is taken into account
(Sect.~\ref{sec:icecube}). To reach $\mathcal{N}\simeq0.04$ over 21 days, the
wind should have a kinetic power
$\dot{E}_{\rm K}\gtrsim3\times10^{45}f_{pp}^{-1}(\eta_{p}/0.1)^{-1}$~erg~s$^{-1}$,
comparable to the Eddington luminosity and about four times the disc luminosity, and ten times larger if the emission
were limited to the two days of the $\gamma$-ray flare. By comparison, the
isotropic $\gamma$-ray luminosity of the jet during the flare was
$(1.9$--$4.0)\times10^{45}$~erg~s$^{-1}$, and a neutrino-to-$\gamma$-ray
fluence ratio of order unity yields $\mathcal{N}\simeq0.04$
(Sect.~\ref{sec:icecube}). With the kinetic power inferred from the
X-ray absorber and the energy budget of the disc, the wind alone is therefore energetically
insufficient to account for the neutrino, unless it draws on a source of energy other than the
radiation of the disc, such as magnetic fields, with a kinetic power several times the disc
luminosity.

\begin{figure}
\centering
\includegraphics[width=\textwidth]{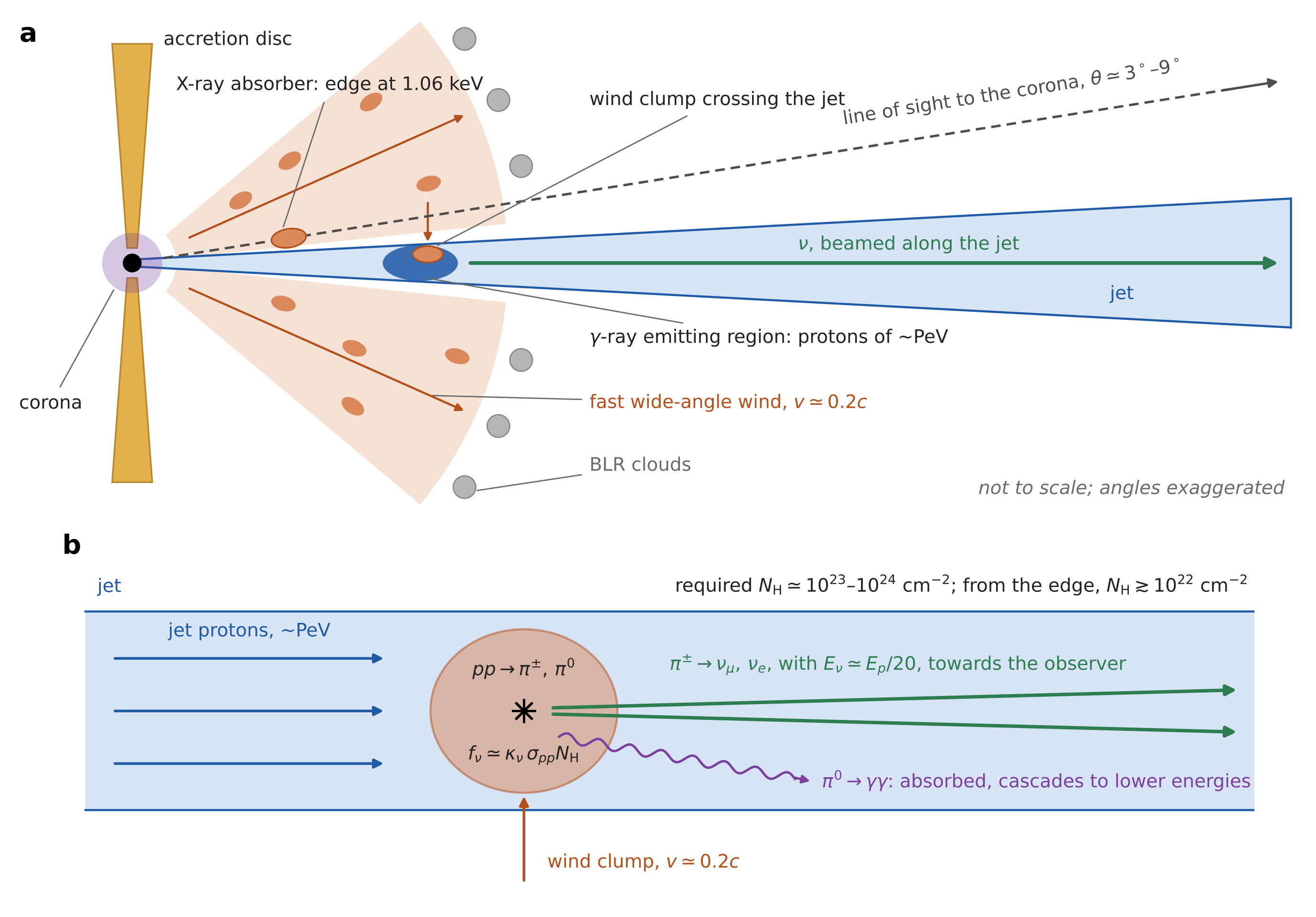}
\caption{\small Schematic geometry of the proposed scenario (not to scale; angles exaggerated).
(a) The jet of \src{} is observed at a small angle ($\theta\simeq3^\circ$--$9^\circ$), so that the
line of sight to the corona runs close to it. A fast, wide-angle wind ($v\simeq0.2c$), launched
between the escape radius ($\simeq50\,r_{\rm g}$) and the radius of the BLR, surrounds the jet: its
clumps on the line of sight produce the absorption edge at 1.06~keV, and those that cross the jet
near the $\gamma$-ray emitting region are the target for the protons accelerated in the jet.
(b) Inelastic $pp$ collisions between the jet protons ($\sim$PeV) and the gas of a clump produce
charged pions, whose decays give neutrinos with $E_{\nu}\simeq E_{p}/20$ beamed towards the observer,
and neutral pions, whose $\gamma$ rays are absorbed in the photon fields and cascade to lower
energies. The required column, $10^{23}$--$10^{24}$~cm$^{-2}$, is 10--100 times the lower limit
derived from the edge.}
\label{fig:geometry}
\end{figure}

An alternative is that the wind does not accelerate the protons, but
provides the target for the protons accelerated in the jet. Collisions of
jet protons with BLR clouds crossing the jet close to the line of sight were
proposed by \citet{DARLAOR1997} to produce $\gamma$-ray flares accompanied by
neutrinos, and the $\gamma$-ray emission from clouds penetrating the base of
AGN jets was studied by \citet{ARAUDO2010}. Interactions between protons
accelerated in the jet and dense gas clouds near the black hole were invoked
for the neutrino IceCube-170922A from TXS~0506+056 \citep{LIU2019}, and the
intrusion of a dense cloud into the jet for its earlier neutrino outburst
\citep{WANGK2023}. In 1H~0323+342, this scenario is favoured by the geometry (Fig.~\ref{fig:geometry}):
since the jet is observed at a small angle (Sect.~\ref{sec:intro}), the
absorber detected along the line of sight lies close to the jet, and a
wide-angle wind would surround it.

For a target column $N_{\rm H}$, the fraction of the energy of the jet
protons transferred to neutrinos of all flavours is
$f_{\nu}\simeq\kappa_{\nu}\,\sigma_{pp}N_{\rm H}$. In inelastic $pp$
collisions, about 17\% of the energy of the proton is transferred to
$\gamma$ rays, and, for a power-law distribution of pions with index 2, the
muon and electron neutrinos carry 0.96 and 0.52 times the energy of the
$\gamma$ rays \citep{KELNER2006}, so that $\kappa_{\nu}\simeq0.25$. The median
energy of event~2 for the signal hypothesis, 129~TeV (38--697~TeV;
Sect.~\ref{sec:icecube}), requires protons of $\sim3$~PeV, since each
neutrino takes about 1/20 of the energy of the parent proton. At these
energies, the inelastic cross-section is $\sigma_{pp}\simeq60$--65~mb
\citep[their Eq.~73]{KELNER2006}, and
$f_{\nu}\simeq1.5\times10^{-4}(N_{\rm H}/10^{22}\,{\rm cm^{-2}})$. The
neutrinos are emitted along the direction of the jet protons. For protons
isotropic in the frame of the jet and a target at rest in the frame of the AGN, the neutrino
emission follows the angular distribution of the energy flux of the protons in the frame of the
AGN, which is proportional to $\delta^{4}$, and the isotropic-equivalent neutrino luminosity is
$L_{\nu}^{\rm iso}\simeq\frac{3}{4}f_{\nu}(\delta^{4}/\Gamma_{\rm L}^{2})P_{p}$, where
$P_{p}$ is the power of the jet protons crossing the wind. With the Doppler and
Lorentz factors of the $\gamma$-ray emitting region, $\delta\simeq17$ and $\Gamma_{\rm L}\simeq12$
(Sect.~\ref{sec:intro}), the neutrino luminosity required to have $\mathcal{N}\simeq0.04$ over the 21 days
of the absorption episode, $L_{\nu}^{\rm iso}\simeq1.5\times10^{44}$~erg~s$^{-1}$, implies
$P_{p}\simeq2.4\times10^{45}(N_{\rm H}/10^{22}\,{\rm cm^{-2}})^{-1}$~erg~s$^{-1}$, and ten times
more for the two days of the $\gamma$-ray flare; with the parameters of the parsec-scale jet
($\delta=5.7$, $\Gamma_{\rm L}\simeq10$), the required power would be 55 times larger. For the column
measured along the line of sight, which is a lower limit, this is comparable to the Eddington
luminosity, about ten times the proton power derived from the SED \citep[$2\times10^{44}$~erg~s$^{-1}$;][]{LAT2009}
and 30--150 times the jet power derived from the radio emission. The required column is
$N_{\rm H}\gtrsim1.2\times10^{23}$~cm$^{-2}$
for $P_{p}=2\times10^{44}$~erg~s$^{-1}$, and $N_{\rm H}\gtrsim(0.3$--$1.5)\times10^{24}$~cm$^{-2}$
for $P_{p}$ equal to the radio estimates of the jet power (21 days). These values assume that the
whole proton power is carried by protons of a few PeV. This is a strong assumption, since the proton
power derived from the SED is that of the bulk motion of cold protons, one for each emitting electron
\citep{LAT2009}: if only a fraction $\eta_{p}$ of it is carried by protons of PeV energies, the
required column scales as $\eta_{p}^{-1}$. Such columns would be reached
if only 1--10\% of oxygen were in the absorbing ionisation stage ($f_{\rm ion}\simeq0.01$--0.1),
which would require gas more ionised than the warm absorber of \citet{MEHDIPOUR2019}, or if denser
clumps, such as BLR clouds, crossed the jet.

This scenario has two attractive features. First, the $\pi^{0}$ decay
$\gamma$ rays, produced together with the neutrinos with about two thirds of
their power \citep{KELNER2006},
would be absorbed in the nuclear photon fields and reprocessed by
electromagnetic cascades to lower energies \citep{ARAUDO2010,WANGK2023}, so
that a neutrino-to-$\gamma$-ray fluence ratio of order unity, as required in
Sect.~\ref{sec:icecube}, would arise naturally, and the cascade
emission could contribute to the $\gamma$-ray flare of October 30--31.
Second, the X-ray emission, dominated by the corona, would not be
significantly affected. However, even with the Doppler factor of the $\gamma$-ray emitting
region, it requires a target column 10--100 times larger than the lower limit derived from the edge,
and larger still for $\eta_{p}<1$.

\begin{figure}
\centering
\includegraphics[width=\textwidth]{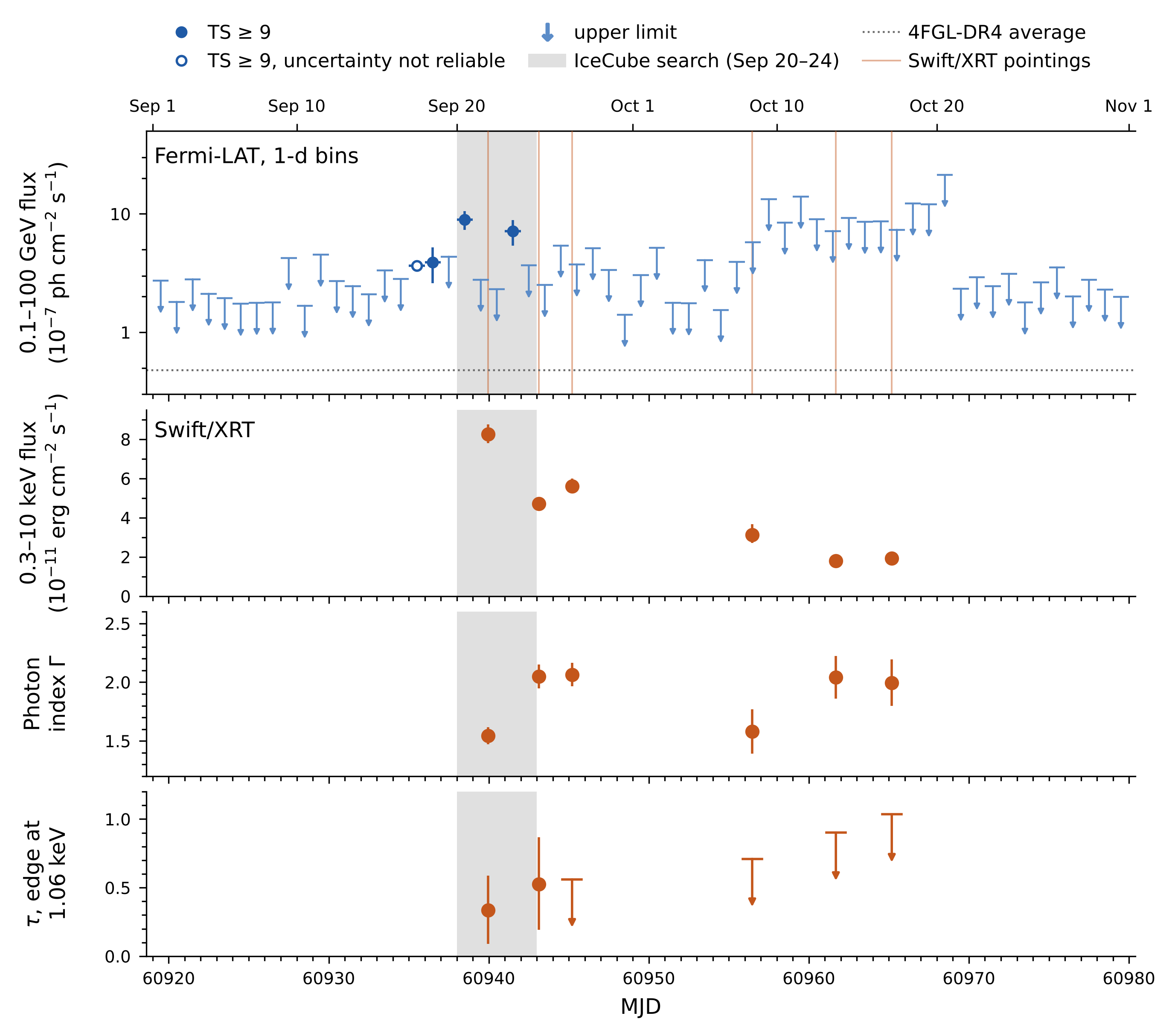}
\caption{\small Light curves of 1H~0323+342 in 2025 September--October. From top to
bottom: \textit{Fermi}-LAT photon flux (0.1--100 GeV, photon index fixed at
$\Gamma=2.82$) in daily bins, with the same symbols as in Fig.~\ref{fig:mwlc};
\textit{Swift}/XRT 0.3--10 keV flux corrected for the Galactic absorption;
XRT photon index; and optical depth of an edge with threshold energy fixed at
1.06~keV, the value found in 2015 (Pearson $\chi^2$), with 90\% intervals
or 90\% upper limits (arrows). The XRT values are those of Table~\ref{tab:xrt2025}, with
uncertainties at the 90\% confidence level. The grey band marks the time window
of the \emph{IceCube} search, 2025 September 20--24 \citep{MAND2025}, the thin
vertical lines the times of the \textit{Swift}/XRT observations, and the dotted
line the average flux in the 4FGL-DR4 catalogue.}
\label{fig:lc2025}
\end{figure}

In 2025 September, 1H~0323+342 underwent a $\gamma$-ray outburst during which
\emph{IceCube} searched for neutrinos from its direction without finding any
\citep{MAND2025}, which offers a comparison with the episode of 2015. I
analysed the LAT data from 2025 September 1 to November 1 with the procedure of
Sect.~\ref{sec:lat}, in daily bins and with the photon index fixed at
$\Gamma=2.82$, and the \textit{Swift}/XRT spectra with the procedure of
Sect.~\ref{sec:xrt} (Table~\ref{tab:xrt2025}; Fig.~\ref{fig:lc2025}).

The $\gamma$-ray activity started on September 17--18 and reached its maximum
on September 20, with a daily flux of
$(8.9\pm1.6)\times10^{-7}$~ph~cm$^{-2}$~s$^{-1}$ (TS~$=75$), about 19 times the
catalogue average, followed by a second peak on September 23,
$(7.1\pm1.8)\times10^{-7}$~ph~cm$^{-2}$~s$^{-1}$ (TS~$=49$). The highest daily
flux was therefore 1.35 times that of 2015 October 30, and the $\gamma$-ray
fluence integrated over the five days of the \emph{IceCube} search,
$5.6\times10^{-5}$~erg~cm$^{-2}$, was 1.8 times that of the two days around
event~2 in 2015 (Sect.~\ref{sec:icecube}). 

The X-ray emission of the jet was also stronger. The \textit{Swift}
observation of September 21, one day after the $\gamma$-ray maximum, found the
source at the highest X-ray flux among the 181 \textit{Swift} observations
analysed by \citet{FOSCHINI2025}, $(8.3\pm0.5)\times10^{-11}$~erg~cm$^{-2}$~s$^{-1}$,
with a hard spectrum, $\Gamma=1.54\pm0.07$. Computed as in
Table~\ref{tab:xbands}, its 2--10 keV flux,
$5.4\times10^{-11}$~erg~cm$^{-2}$~s$^{-1}$, was 3.6 times the highest value of
2015. In the following observations the spectrum softened ($\Gamma\simeq2.0$,
except for $\Gamma=1.58\pm0.19$ on October 8), and the flux decreased to
$1.8\times10^{-11}$~erg~cm$^{-2}$~s$^{-1}$ by mid-October.

The outburst was also studied by \citet{THEKKOTH2026}, with LAT, \textit{Swift} and
\textit{NuSTAR} data. The photon indices of their XRT spectra agree with those of
Table~\ref{tab:xrt2025}, and their LAT fluxes in the two intervals selected for the SED,
$(2.5$--$2.7)\times10^{-7}$~ph~cm$^{-2}$~s$^{-1}$, agree with the average of the daily fluxes of
Fig.~\ref{fig:lc2025} in the same intervals, $(2.1$--$2.8)\times10^{-7}$~ph~cm$^{-2}$~s$^{-1}$. There are,
however, some discrepancies. Their average flux over September 15--30,
$3.05\times10^{-6}$~ph~cm$^{-2}$~s$^{-1}$, is about 12 times the average of the daily fluxes in the same
period, $2.4\times10^{-7}$~ph~cm$^{-2}$~s$^{-1}$, and twice their own highest flux in 12-h bins. The
first interval selected for the SED (September 21--23) combines the X-ray flare of September 21,
observed when the daily $\gamma$-ray flux was at its minimum (TS~$<2$ on September 21 and 22), with the
second $\gamma$-ray peak of September 23, so that the X-ray and $\gamma$-ray data are not simultaneous.
Their halving time of $0.84\pm0.30$~h at $\gamma$ rays is shorter than the width of their 3-h bins, and
corresponds to a decrease of the flux by a factor of about 12 between two consecutive bins. Their
dereddened UVOT fluxes, corrected with $E(B-V)=0.561$, three times the value adopted here from the same
map \citep{SCHLAFLY2011}, differ from those of Table~\ref{tab:uvot} by factors from 0.4 ($V$) to about
7 (UVM2). Finally, they describe the outburst of 2025 as the second since 2013, whereas the episode of
2015 studied here reached a daily peak flux only 26\% lower.

The \textit{Swift} spectra show at most a marginal indication of the
absorber. With the criterion adopted for 2015, no additional component is
required, and an edge at the energy found in 2015 is found on September 25 with
a significance of 98.7--99.7\%, depending on the weighting of the $\chi^2$, and
an optical depth of about 0.5, half of the largest values of 2015
(Sect.~\ref{sec:xrt}). The absorber was therefore weaker than in 2015, or
absent, during the outburst, and it was not detected after September 25,
although the upper limits on the optical depth are not constraining for the
October spectra.

In 2025, therefore, the jet was more active than in 2015, both at $\gamma$ rays
and in X-rays, whereas the absorber was weaker or absent. In the scenario in
which the wind is the target of the jet, the
neutrino luminosity scales as $P_{p}N_{\rm H}$, so that a more powerful jet
crossing a column at least twice smaller would give a neutrino output
comparable with, or smaller than, that of 2015, and therefore a probability of
detecting one neutrino of a few per cent at most. The non-detection of 2025 is
consistent with this scenario, but it does not favour it over the
alternatives. If the neutrino and $\gamma$-ray fluences were equal, the
$\gamma$-ray fluence of 2025 would correspond to $\mathcal{N}\simeq0.06$ (0.09 for
$\Gamma_{\nu}=2.0$; Sect.~\ref{sec:icecube}), so that the probability of
detecting no neutrino was 94\% (92\%) even without any target, and the
non-detection reduces the likelihood of a scenario in which the neutrino comes
from the jet alone only by a factor of 0.94. Moreover, the \emph{IceCube} upper limit,
$E^{2}dN/dE=5.3\times10^{-2}$~GeV~cm$^{-2}$ for muon neutrinos with an $E^{-2}$
spectrum, corresponds, in the range 0.7--500~TeV that contains 90\% of the
expected events \citep{MAND2025}, to an all-flavour fluence of
$1.7\times10^{-3}$~erg~cm$^{-2}$, i.e. 30 times the $\gamma$-ray fluence, and
does not constrain a neutrino-to-$\gamma$-ray fluence ratio of order unity.
Finally, the association of event~2 with 1H~0323+342 is itself not established
(Sect.~\ref{sec:disc:chance}).

The 2025 data also show that the depth of the edge is not simply set by the
luminosity of the corona. On September 25 and 27, the spectrum was soft
($\Gamma\simeq2.05$), and the 0.3--2 keV flux,
(2.7--3.2)$\times10^{-11}$~erg~cm$^{-2}$~s$^{-1}$, was higher than on 2015
October 22 ($2.3\times10^{-11}$~erg~cm$^{-2}$~s$^{-1}$; Table~\ref{tab:xbands}),
when the deepest edge was observed, but the optical depth was smaller
($\tau\simeq0.5$ and $<0.6$, versus 0.99). The same holds for the disc: between September 21 and 27,
the dereddened UVW2 flux density, 1.97--2.17~mJy, exceeded that of 2015 October 22, 1.80~mJy
(Sect.~\ref{sec:uvot}). The comparison between the two episodes
is therefore consistent with the scenario in which the wind is the target of
the jet, but cannot be taken as evidence for it. The comparison of the public
\emph{IceCube} data with the other $\gamma$-ray flares and X-ray edges of the source
(Sect.~\ref{sec:disc:chance}) finds no other analogous coincidence, but the
joint state occurred only once in the period covered by those data.

\section{Chance coincidence}
\label{sec:disc:chance}

Event~2 arrived during a state of $\gamma$-ray activity and while the X-ray absorber was
present. I estimated the probability of each coincidence separately and then together.

Absorption edges are found in 27 of the 181 \textit{Swift} spectra analysed
by \citet{FOSCHINI2025} (15\%), and edges between 1.0 and 1.2~keV in five of
them (2.8\%), three of which are those of 2015 October--November.

To estimate the probability that event~2 arrived by chance
during a state of $\gamma$-ray activity, I used the light curve of \src{} of the \Fermi-LAT Light
Curve Repository \citep{ABDOLLAHI2023}, with 3-day bins and the photon index fixed, from 2008 August
to 2026 November (2150 bins, with a flux for $\mathrm{TS}\geq4$ and an upper limit otherwise). The
event falls in the bin from 2015 October~31 to November~3, with
$F_\gamma=(1.9\pm0.7)\times10^{-7}$~\phflux{} ($\mathrm{TS}=12.7$), which follows the bin with the highest
flux of the episode, October 28--31, with $F_\gamma=(3.3\pm0.8)\times10^{-7}$~\phflux{}
($\mathrm{TS}=33.4$). The fraction of bins with a flux equal to or higher than that of the bin of
event~2 is 5.9\% over the whole mission and 10.8\% over the period of the \emph{IceCube} search (2012
April -- 2017 May). For the flux of the preceding bin, the fractions are 1.9\% and 3.9\%,
respectively, and the fraction of time within one bin from such a state is 4.2\% and 8.0\%. These
values are consistent with the chance probability $p_\gamma=8\%$ found by \citet{FRANCKOWIAK2020}:
the coincidence of event~2 with the $\gamma$-ray activity is not significant by itself, and its
threshold is set by the observed flux.

To combine the two electromagnetic conditions, taking into account the actual sampling of the
\textit{Swift} observations and any correlation between the X-ray and $\gamma$-ray states, I
computed the fraction of time, over the period of the \emph{IceCube} search, in which the 3-day bin of the
LAT light curve has a flux equal to or higher than that of the bin of event~2 and, at the same
time, the \textit{Swift} observation closest in time, within 3~days, shows an edge between 1.0 and
1.2~keV in the table of \citet{FOSCHINI2025}; in 2015, the closest observation started 10~h after
event~2. The fraction is 0.28\% (0.11\% and 0.32\% for a maximum separation of 1 and 10 days),
twice the product of the separate fractions (10.8\% and 1.25\%), because the two states tend to occur
together.

The absorber is not, however, a regular companion of the $\gamma$-ray outbursts. In the episodes of
the 3-day LAT light curve with $\mathrm{TS}\geq25$ and a flux above five times the catalogue average
that have simultaneous \textit{Swift} observations (2008 November, 2013 July and August--September,
2014 December and 2025 September), none of the 13 spectra shows an edge, compared with about two
expected for the frequency of 15\% found by \citet{FOSCHINI2025} (probability 12\%). At the highest
$\gamma$-ray fluxes, the X-ray spectrum is hard ($\Gamma\simeq1.5$ on 2013 August~30 and 2025
September~21), as expected if it is dominated by the jet. With the flux of the bin of event~2 as
threshold, only one of the 16 spectra taken during $\gamma$-ray activity shows an edge, that of 2015
October~31. Apart from those of 2015 October--November, the edges between 1.0 and 1.2~keV were
observed during states of moderate $\gamma$-ray activity: on 2013 September~27, three weeks after the
brightest outburst of the light curve, and on 2020 August~4.

Over the period of the search, 0.096 background events with $\log(E_{\rm reco}/{\rm GeV})\geq3.90$,
the energy of event~2, are expected within $0.64^\circ$ of \src{}, the distance of event~2
(Sect.~\ref{sec:icecube}). If the arrival times of these events are independent of the state of the
source, the expected number of such events during a state of $\gamma$-ray activity and X-ray
absorption is $2.7\times10^{-4}$ ($1.1$--$3.1\times10^{-4}$ for a maximum separation of 1 and
10 days), which gives a chance probability $p\simeq3\times10^{-4}$, i.e. $3.5\sigma$ (one-sided).
This is a local value: the energy threshold and the radius are those of event~2, and the energy
range of the edge, the $\gamma$-ray threshold and the time window are set by the observed state of
the source, as is unavoidable for a first occurrence, while the inclusion of the episode of 2015 in
the light curves makes the fractions conservative. The physical mechanism that motivates the
combination of the two conditions, the interaction of protons accelerated in the jet with dense gas
crossing it, was instead proposed independently of this event, for BLR clouds and for TXS~0506+056
\citep{DARLAOR1997,LIU2019,WANGK2023}, whereas its identification with the X-ray absorber of \src{}
is suggested here. Since \src{} was singled out by the doublet found by
\citet{ICECUBE2019}, a similar coincidence could have been found for other candidate sources. Such a
coincidence requires a state of $\gamma$-ray activity, so I considered only the sources whose
$\gamma$-ray flux is variable at 99\% confidence in the yearly light curves of the 4FGL-DR4 catalogue
($\mathrm{Variability\_Index}>27.69$ for 14 intervals; it is 267 for \src{}). The revised
classification of the sources of the 4FGL-DR2 catalogue by \citet{FOSCHINI2022} does not change
the samples, since all those with $\delta_{\rm J2000}>-5^{\circ}$ are active galactic nuclei also in
the 4FGL-DR4 catalogue, the remaining ones being new sources of the later releases. Of the 1105 active
galactic nuclei of the 4FGL-DR4 catalogue used in Sect.~\ref{sec:icecube} as a proxy for the 3LAC
sample searched by \citet{ICECUBE2019}, 647 are variable. With the background rate at the
declination of \src{} and the same fraction of time in the two states, about 0.17 such coincidences
would be expected for them by chance over the period of the search, i.e. a probability of
$\sim16\%$; for all the 956 variable active galactic nuclei of the 4FGL-DR4 catalogue with
$\delta_{\rm J2000}>-5^{\circ}$, the expected number is 0.26, i.e. a probability of $\sim23\%$
(26\% and 46\%, respectively, if the sources without significant variability are included). An
absorber like that of \src{} can only be detected against the X-ray emission of a disc corona, which
is not observed in BL~Lac objects: if only the variable flat-spectrum radio quasars, narrow-line
Seyfert~1 and Seyfert galaxies are considered, with the classification of \citet{FOSCHINI2022}
where available (381 sources), the probability is $\sim10\%$. These values are only indicative:
they refer to the same thresholds adopted for \src{}, and they are upper limits, since few of these
sources have an X-ray coverage comparable with that of \src{}, although other combinations of
wavelengths could have been considered for them. They show
that the trial factor is not negligible, but much smaller than the number of sources. The combination of the $\gamma$-ray and X-ray conditions therefore reduces the
local chance probability of event~2 by more than two orders of magnitude, but it does not establish
the association.

Finally, I searched the public \emph{IceCube} data, which cover 2011 May -- 2018 July, for other events
during the $\gamma$-ray episodes and the X-ray edges of that period. In the 13 episodes of the 3-day LAT
light curve with $\mathrm{TS}\geq25$ and a flux above five times the catalogue average that fall in
this period (2011 October -- 2015 October; 33 bins, i.e. 99 days, in total), including the brightest one
of 2013 August--September, there is one event with $\log(E_{\rm reco}/{\rm GeV})\geq3.45$ within
$1.7^{\circ}$ of \src{} (2012 December~16, with $\log(E_{\rm reco}/{\rm GeV})=3.53$ and an angular
uncertainty of $2.3^{\circ}$), compared with 0.36 expected from the background, and none with
$\log(E_{\rm reco}/{\rm GeV})\geq3.90$ within $0.64^{\circ}$. The events with an angular uncertainty
below $1^{\circ}$ and within twice that uncertainty from \src{} are three, all with
$\log(E_{\rm reco}/{\rm GeV})<3$, compared with 2.5 expected. In the 11 windows of $\pm1.5$~d
around the X-ray observations with an edge in the same period, the only events are those of the
doublet of 2015 October~31; none was found around the other edges between 1.0 and 1.2~keV (2013
September~27, 2015 October~22 and November~12). The $\gamma$-ray fluence of the 13 episodes is 75 times
that of the 3-day bin of event~2: if the neutrino rate were proportional to the $\gamma$-ray flux, the
probability that the only high-energy event close to \src{} falls in that bin would be equal to its
fraction of the $\gamma$-ray fluence over the period of the public data, 0.2--0.5\% depending on the
treatment of the upper limits. The data therefore favour a production of neutrinos limited to the
rare states in which the $\gamma$-ray activity coincides with the X-ray absorber, rather than one
proportional to the $\gamma$-ray flux. Since the joint state occurred only once in the period covered
by the public \emph{IceCube} data, and the expected number of events is much smaller than one in each
window, this preference cannot yet be tested on an independent sample.

\section{Final Remarks}
\label{sec:final}

The two \emph{IceCube} events of 2015 October~31 arrived while \src{} was active at $\gamma$ rays, about one
day after the peak of a flare that reached 14 times the catalogue average, and while an X-ray absorber
was present along the line of sight. The reanalysis of the \textit{Swift}/XRT spectra confirms an
absorption edge at a rest-frame energy of $1.06\pm0.05$~keV on October~22 and 31, with optical depths
of 0.6--1.0, and a marginal one on November~12, whereas no edge is required on October~15 and
November~5. The depth of the edge follows the soft X-ray flux of the corona rather than the emission
of the jet, and the UV emission of the disc, measured with UVOT, varied together with the soft X-rays;
the disc luminosity, $\simeq7\times10^{44}$~erg~s$^{-1}$, is about 0.25 times the Eddington luminosity. During the brighter $\gamma$-ray outburst of 2025 September, when no neutrinos were
detected, the jet was more active, at $\gamma$ rays and in X-rays, while the absorber was at most
marginally detected. The neutrino doublet is not significant by itself, and attributing both events
to the source would require a neutrino luminosity well above the Eddington limit: the most plausible
scenario is that only the more energetic event is astrophysical, with a neutrino-to-$\gamma$-ray
fluence ratio of order unity allowed by the Eddington bias.

To the question in the title, the data give a partial answer. If the absorber is a fast outflow of
O\,\textsc{vii} or O\,\textsc{viii} at 0.2--0.35$c$, its kinetic power is a few per cent of that of
the jet if it is launched near the escape radius, and cannot exceed the disc luminosity, which limits
its distance to $\lesssim5\times10^{16}$~cm; even at this limit, the wind alone falls short by a factor
of about five of the power needed to produce the neutrino, and its $\gamma$-ray emission would be negligible with
respect to that of the flare. The jet remains the most plausible accelerator of the protons, both for
its power and for the variability of the $\gamma$-ray emission. The wind could instead provide the
target: with the Doppler factor of the $\gamma$-ray emitting region, $\delta\simeq17$, the required
column, $10^{23}$--$10^{24}$~cm$^{-2}$, is 10--100 times the lower limit derived from the edge, and
even larger if only a fraction of the proton power of the jet is carried by protons of PeV energies.
Such a column could be reached if only a small fraction of oxygen is in the absorbing ionisation
stage, or if denser clumps, such as BLR clouds, cross the jet. The probability that a background event as
energetic as the neutrino arrives by chance so close to \src{} while the source is both active at
$\gamma$ rays and absorbed in X-rays is $\sim3\times10^{-4}$ for thresholds set by the observed event,
and $\sim0.1$--0.2 after the trials over the other variable $\gamma$-ray active galactic nuclei, for
the same thresholds, so that the association cannot yet be considered established.
Nevertheless, in the available data the only neutrino recorded close to \src{} arrived during a
$\gamma$-ray outburst accompanied by an X-ray edge, in 2015. In 2025 the situation was similar, with a
more active jet but an edge that was at most marginal, and the \emph{IceCube} upper limit does not
constrain a neutrino-to-$\gamma$-ray fluence ratio of order unity. No other analogous coincidence is
found in the public \emph{IceCube} data of 2011--2018: neither the brightest $\gamma$-ray outbursts, which
were not accompanied by an edge, nor the other edges, observed during states of moderate
$\gamma$-ray activity, coincide with high-energy events, and a neutrino rate proportional to the
$\gamma$-ray flux is disfavoured. With the available data, the only plausible scenario for the origin
of the neutrino, if it is astrophysical, is therefore the interaction of protons accelerated in the
jet with a dense target crossing it, during the rare states in which an active jet and the absorber
are both present. The mechanism had been proposed independently of this event, for clouds of the
BLR and for TXS~0506+056 \citep{DARLAOR1997,LIU2019,WANGK2023}, whereas its identification with the
X-ray absorber of \src{} is suggested here; since the joint state occurred only once in the period
covered by the public \emph{IceCube} data, it will have to be tested with future states of this kind.

Three kinds of observations could test this scenario. High-resolution X-ray spectroscopy could
measure the velocity and the ionisation of the absorber, and hence its column density and kinetic
power, removing the ambiguity between slow absorption by Fe L-shell ions and fast absorption by
oxygen. Near 1~keV, this currently requires the gratings on board \textit{XMM-Newton}, since the
gate valve of the \textit{XRISM}/Resolve spectrometer, still closed, limits its band to energies
above $\sim1.7$~keV. After the re-entry of \textit{Swift} in 2026 November, the X-ray follow-up of
the $\gamma$-ray flares will have to rely on other soft X-ray telescopes able to respond rapidly,
such as the Follow-up X-ray Telescope on board \textit{Einstein Probe}, and on \textit{XMM-Newton}:
exposures longer than the \textit{Swift} snapshots would allow the absorber to be followed on the
time scales of hours found with \textit{XMM-Newton}. Finally, the comparison of the neutrino data
with the $\gamma$-ray flares and the X-ray edges of \src{}, which in the public \emph{IceCube} data includes
only one joint state, should be extended to the future states of this kind, to test whether neutrino
emission requires both an active jet and a dense target crossing it, a test that will become more
stringent with the next generation of neutrino telescopes.

\section*{Acknowledgements}
I would like to thank Neng-Hui Liao of Guizhou University: the idea to examine in greater detail the possible association of 1H 0323+342 with \emph{IceCube} neutrinos arose from an enjoyable discussion with him during his visit here at the Observatory.
This research has made use of data, software and/or web tools obtained from the High Energy Astrophysics Science Archive Research Center (HEASARC), a service of the Astrophysics Science Division at NASA/GSFC and of the Smithsonian Astrophysical Observatory's High Energy Astrophysics Division.
This research has made use of data from the MOJAVE database that is maintained by the MOJAVE team \citep{LISTER2018}.

\section*{Software}
Large language models were used as assistants: Claude (Opus~5.5, Anthropic;
\url{https://claude.ai}), Grok (v 4.7, xAI; \url{https://grok.com}), and Gemini (3 Flash, Google; \url{https://gemini.google.com}). Other software packages: HEASoft v 6.37.1 with XRTDAS v 3.7.2 \citep{CAPALBI2005}, \texttt{xspec} v 13.0.1 \citep{ARNAUD1996}, Fermitools v 2.5.3 \citep{FERMITOOLS2019}, LATSourceModel \citep{JOHNSON2024}, Astropy \citep{ASTROPY2013,ASTROPY2018,ASTROPY2022}, NumPy \citep{NUMPY2020}, SciPy \citep{SCIPY2020}.


\begin{thebibliography}{}
\bibitem[Aartsen et al.(2020)]{AARTSEN2020} Aartsen, M.~G., et al., 2020, Phys. Rev. Lett. 124, 051103.

\bibitem[Abdo et al.(2009a)]{LAT2009A} Abdo, A.~A., et al., 2009a, ApJ 699, 976.

\bibitem[Abdo et al.(2009b)]{LAT2009} Abdo, A.~A., et al., 2009b, ApJ 707, L142.

\bibitem[Abdollahi et al.(2020)]{ABDOLLAHI2020} Abdollahi, S., et al., 2020, ApJS 247, 33.

\bibitem[Abdollahi et al.(2023)]{ABDOLLAHI2023} Abdollahi, S., et al., 2023, ApJS 265, 31.

\bibitem[Ackermann et al.(2015)]{ACKERMANN2015} Ackermann, M., et al., 2015, ApJ 810, 14.

\bibitem[Ajello et al.(2021)]{AJELLO2021} Ajello, M., et al., 2021, ApJ 921, 144.

\bibitem[Ant\'on et al.(2008)]{ANTON2008} Ant\'on, S., et al., 2008, A\&A 490, 583.

\bibitem[Araudo et al.(2010)]{ARAUDO2010} Araudo, A.~T., et al., 2010, A\&A 522, A97.

\bibitem[Arnaud(1996)]{ARNAUD1996} Arnaud, K.~A., 1996, in: ``Astronomical Data Analysis Software and Systems V'', edited by G.~H. Jacoby and J. Barnes, ASP Conf. Ser. 101, p. 17.

\bibitem[Asada \& Nakamura(2012)]{ASADA2012} Asada, K., \& Nakamura, M., 2012, ApJ 745, L28.

\bibitem[Astropy Collaboration et al.(2013)]{ASTROPY2013} Astropy Collaboration, et al., 2013, A\&A 558, A33.

\bibitem[Astropy Collaboration et al.(2018)]{ASTROPY2018} Astropy Collaboration, et al., 2018, AJ 156, 123.

\bibitem[Astropy Collaboration et al.(2022)]{ASTROPY2022} Astropy Collaboration, et al., 2022, ApJ 935, 167.

\bibitem[Atwood et al.(2009)]{ATWOOD2009} Atwood, W.~B., et al., 2009, ApJ 697, 1071.

\bibitem[Ballet et al.(2023)]{BALLET2023} Ballet, J., et al., 2023, arXiv:2307.12546.

\bibitem[Berton et al.(2016)]{BERTON2016} Berton, M., et al., 2016, A\&A 591, A88.

\bibitem[Blandford \& K\"onigl(1979)]{BK1979} Blandford, R.~D., \& K\"onigl, A., 1979, ApJ 232, 34.

\bibitem[Blustin et al.(2005)]{BLUSTIN2005} Blustin, A.~J., et al., 2005, A\&A 431, 111.

\bibitem[Breeveld et al.(2011)]{BREEVELD2011} Breeveld, A.~A., et al., 2011, in: ``Gamma Ray Bursts 2010'', AIP Conf. Proc. 1358, p. 373.

\bibitem[Bruel et al.(2018)]{BRUEL2018} Bruel, P., et al., 2018, arXiv:1810.11394.

\bibitem[Burrows et al.(2005)]{BURROWS2005} Burrows, D.~N., et al., 2005, Space Sci. Rev. 120, 165.

\bibitem[Capalbi et al.(2005)]{CAPALBI2005} Capalbi, M., et al., 2005, The \emph{Swift} XRT Data Reduction Guide, version 1.2.

\bibitem[Cardelli et al.(1989)]{CARDELLI1989} Cardelli, J.~A., Clayton, G.~C., \& Mathis, J.~S., 1989, ApJ 345, 245.

\bibitem[Casertano et al.(2026)]{CASERTANO} Casertano, S., et al. (H0DN Collaboration), 2026, A\&A 708, A166.

\bibitem[Cash(1979)]{CASH1979} Cash, W., 1979, ApJ 228, 939.

\bibitem[Chernoff(1954)]{CHERNOFF1954} Chernoff, H., 1954, Ann. Math. Stat. 25, 573.

\bibitem[D'Ammando et al.(2025)]{DAMMANDO2025} D'Ammando, F., et al., 2025, ATel 17411.

\bibitem[Dar \& Laor(1997)]{DARLAOR1997} Dar, A., \& Laor, A., 1997, ApJ 478, L5.

\bibitem[de Menezes et al.(2020)]{DEMENEZES2020} de Menezes, R., et al., 2020, Ap\&SS 365, 12.

\bibitem[Doi et al.(2018)]{DOI2018} Doi, A., et al., 2018, ApJ 857, L6.

\bibitem[Evans et al.(2014)]{EVANS2014} Evans, P.~A., et al., 2014, ApJS 210, 8.

\bibitem[Falcone et al.(2004)]{FALCONE2004} Falcone, A.~D., et al., 2004, ApJ 613, 710.

\bibitem[Fermi Science Support Development Team(2019)]{FERMITOOLS2019} Fermi Science Support Development Team, 2019, Fermitools: Fermi Science Tools, Astrophysics Source Code Library, ascl:1905.011.

\bibitem[Foschini(2012)]{FOSCHINI2012} Foschini, L., 2012, in: ``Nuclei of Seyfert galaxies and QSOs - Central engine \& conditions of star formation'', November 6-8, 2012, Bonn (Germany), Proceedings of Science, Seyfert 2012, id 10.

\bibitem[Foschini(2020)]{FOSCHINI2020} Foschini, L., 2020, Universe 6, 136.

\bibitem[Foschini(2025)]{FOSCHINI2025} Foschini, L., 2025, in: ``Highly accreting supermassive black holes across all cosmic times: from the local Universe to cosmic dawn'', December 1-5, 2025, Vitacura, Santiago (Chile), arXiv:2512.01053.

\bibitem[Foschini et al.(2009)]{FOSCHINI2009} Foschini, L., et al., 2009, Adv. Space Res. 43, 889.

\bibitem[Foschini et al.(2015)]{FOSCHINI2015} Foschini, L., et al., 2015, A\&A 575, A13.

\bibitem[Foschini et al.(2019)]{FOSCHINI2019} Foschini, L., et al., 2019, Universe 5, 199.

\bibitem[Foschini et al.(2022)]{FOSCHINI2022} Foschini, L., et al., 2022, Universe 8, 587.

\bibitem[Foschini et al.(2024)]{FOSCHINI2024} Foschini, L., et al., 2024, Universe 10, 156.

\bibitem[Franckowiak et al.(2020)]{FRANCKOWIAK2020} Franckowiak, A., et al., 2020, ApJ 893, 162.

\bibitem[Fuhrmann et al.(2016)]{FUHRMANN2016} Fuhrmann, L., et al., 2016, RAA 16, 176.

\bibitem[Gehrels(1986)]{GEHRELS1986} Gehrels, N., 1986, ApJ 303, 336.

\bibitem[Gehrels et al.(2004)]{GEHRELS2004} Gehrels, N., et al., 2004, ApJ 611, 1005.

\bibitem[Hada et al.(2018)]{HADA2018} Hada, K., et al., 2018, ApJ 860, 141.

\bibitem[Harris et al.(2020)]{NUMPY2020} Harris, C.~R., et al., 2020, Nature 585, 357.

\bibitem[Helene(1983)]{HELENE1983} Helene, O., 1983, Nucl. Instrum. Methods Phys. Res. 212, 319.

\bibitem[HI4PI Collaboration(2016)]{HI4PI} HI4PI Collaboration, et al., 2016, A\&A 594, A116.

\bibitem[Humphrey et al.(2009)]{HUMPHREY2009} Humphrey, P.~J., et al., 2009, ApJ 693, 822.

\bibitem[IceCube Collaboration et al.(2018a)]{ICECUBE2018A} IceCube Collaboration, et al., 2018a, Science 361, eaat1378.

\bibitem[IceCube Collaboration(2018b)]{ICECUBE2018B} IceCube Collaboration, 2018b, Science 361, 147.

\bibitem[IceCube Collaboration(2019)]{ICECUBE2019} IceCube Collaboration, 2019, in: ``36th International Cosmic Ray Conference (ICRC2019)'', July 24 - August 1, 2019, Madison (USA), arXiv:1908.05526.

\bibitem[IceCube Collaboration(2021)]{ICECUBE2021} IceCube Collaboration, 2021, IceCube Data for Neutrino Point-Source Searches Years 2008--2018, arXiv:2101.09836, doi:10.21234/sxvs-mt83.

\bibitem[IceCube Collaboration(2022)]{ICECUBE2022} IceCube Collaboration, 2022, Science 378, 538.

\bibitem[Inoue et al.(2022)]{INOUE2022} Inoue, S., et al., 2022, arXiv:2207.02097.

\bibitem[Itoh et al.(2014)]{ITOH2014} Itoh, R., et al., 2014, PASJ 66, 108.

\bibitem[Johnson(2024)]{JOHNSON2024} Johnson, T.~J., 2024, LATSourceModel (make4FGLxml), version 1.10.11, \url{https://github.com/physicsranger/make4FGLxml}.

\bibitem[Kawaguchi(2003)]{KAWAGUCHI2003} Kawaguchi, T., 2003, ApJ 593, 69.

\bibitem[Kelner et al.(2006)]{KELNER2006} Kelner, S.~R., Aharonian, F.~A., \& Bugayov, V.~V., 2006, Phys. Rev. D 74, 034018; Erratum: 2009, Phys. Rev. D 79, 039901.

\bibitem[Kovalev et al.(2020)]{KOVALEV2020} Kovalev, Y.~Y., et al., 2020, MNRAS 495, 3576.

\bibitem[L\"ahteenm\"aki et al.(2017)]{LAHTEENMAKI2017} L\"ahteenm\"aki, A., et al., 2017, A\&A 603, A100.

\bibitem[Lamastra et al.(2016)]{LAMASTRA2016} Lamastra, A., et al., 2016, A\&A 596, A68.

\bibitem[Lamastra et al.(2017)]{LAMASTRA2017} Lamastra, A., et al., 2017, A\&A 607, A18.

\bibitem[Landt et al.(2017)]{LANDT2017} Landt, H., et al., 2017, MNRAS 464, 2565.

\bibitem[Learned \& Pakvasa(1995)]{LEARNED1995} Learned, J.~G., \& Pakvasa, S., 1995, Astropart. Phys. 3, 267.

\bibitem[Leighly et al.(1997)]{LEIGHLY1997} Leighly, K., et al., 1997, ApJ 489, L25.

\bibitem[Le\'on-Tavares et al.(2014)]{LEONTAVARES2014} Le\'on-Tavares, J., et al., 2014, ApJ 795, 58.

\bibitem[Liodakis et al.(2018)]{LIODAKIS2018} Liodakis, I., et al., 2018, ApJ 866, 137.

\bibitem[Lister et al.(2016)]{LISTER2016} Lister, M.~L., et al., 2016, AJ 152, 12.

\bibitem[Lister et al.(2018)]{LISTER2018} Lister, M.~L., et al., 2018, ApJS 234, 12.

\bibitem[Lister et al.(2019)]{LISTER2019} Lister, M.~L., et al., 2019, ApJ 874, 43.

\bibitem[Liu et al.(2018)]{LIU2018} Liu, R.-Y., et al., 2018, ApJ 858, 9.

\bibitem[Liu et al.(2019)]{LIU2019} Liu, R.-Y., et al., 2019, Phys. Rev. D 99, 063008.

\bibitem[Longo et al.(2025)]{LONGO2025} Longo, F., et al., 2025, ATel 17407.

\bibitem[Lott et al.(2012)]{LOTT2012} Lott, B., et al., 2012, A\&A 544, A6.

\bibitem[Ma et al.(2025)]{MA2025} Ma, Z.-P., et al., 2025, arXiv:2511.06707.

\bibitem[Mand \& Blaufuss(2025)]{MAND2025} Mand, A., \& Blaufuss, E., 2025, ATel 17423.

\bibitem[Mattox et al.(1996)]{MATTOX1996} Mattox, J.~R., et al., 1996, ApJ 461, 396.

\bibitem[Mehdipour \& Costantini(2019)]{MEHDIPOUR2019} Mehdipour, M., \& Costantini, E., 2019, A\&A 625, A25.

\bibitem[Page \& Thorne(1974)]{PAGE1974} Page, D.~N., \& Thorne, K.~S., 1974, ApJ 191, 499.

\bibitem[Paliya et al.(2014)]{PALIYA2014} Paliya, V.~S., et al., 2014, ApJ 789, 143.

\bibitem[Paliya et al.(2015)]{PALIYA2015} Paliya, V.~S., et al., 2015, AJ 149, 41.

\bibitem[Pan et al.(2018)]{PAN2018} Pan, H.-W., et al., 2018, ApJ 866, 69.

\bibitem[Peretti et al.(2023)]{PERETTI2023} Peretti, E., et al., 2023, MNRAS 526, 181.

\bibitem[Poole et al.(2008)]{POOLE2008} Poole, T.~S., et al., 2008, MNRAS 383, 627.

\bibitem[Protassov et al.(2002)]{PROTASSOV2002} Protassov, R., et al., 2002, ApJ 571, 545.

\bibitem[Roming et al.(2005)]{ROMING2005} Roming, P.~W.~A., et al., 2005, Space Sci. Rev. 120, 95.

\bibitem[Rosa et al.(2025)]{ROSA2025} Rosa, V., et al., 2025, A\&A 698, A160.

\bibitem[Sakai et al.(2026)]{SAKAI2026} Sakai, N., et al., 2026, arXiv:2606.17490.

\bibitem[Scargle et al.(2013)]{SCARGLE2013} Scargle, J.~D., et al., 2013, ApJ 764, 167.

\bibitem[Schlafly \& Finkbeiner(2011)]{SCHLAFLY2011} Schlafly, E.~F., \& Finkbeiner, D.~P., 2011, ApJ 737, 103.

\bibitem[Shakura \& Sunyaev(1973)]{SHAKURA1973} Shakura, N.~I., \& Sunyaev, R.~A., 1973, A\&A 24, 337.

\bibitem[Shao et al.(2025)]{SHAO2025} Shao, X., et al., 2025, MNRAS 536, 1344.

\bibitem[Sironi \& Spitkovsky(2009)]{SIRONI2009} Sironi, L., \& Spitkovsky, A., 2009, ApJ 698, 1523.

\bibitem[Strotjohann et al.(2019)]{STROTJOHANN2019} Strotjohann, N.~L., et al., 2019, A\&A 622, L9.

\bibitem[Thekkoth et al.(2026)]{THEKKOTH2026} Thekkoth, A., Paliya, V.~S., \& Kharb, P., 2026, JHEAp 54, 100679.

\bibitem[Vaughan et al.(2003)]{VAUGHAN2003} Vaughan, S., et al., 2003, MNRAS 345, 1271.

\bibitem[Verner et al.(1996)]{VERNER1996} Verner, D.~A., et al., 1996, ApJ 465, 487.

\bibitem[Virtanen et al.(2020)]{SCIPY2020} Virtanen, P., et al., 2020, Nature Methods 17, 261.

\bibitem[Wajima et al.(2014)]{WAJIMA2014} Wajima, K., et al., 2014, ApJ 781, 75.

\bibitem[Wang et al.(2016)]{WANG2016} Wang, F., et al., 2016, ApJ 824, 149.

\bibitem[Wang et al.(2023)]{WANGK2023} Wang, K., et al., 2023, Universe 9, 1.

\bibitem[Wang \& Loeb(2016)]{WANGLOEB2016} Wang, X., \& Loeb, A., 2016, JCAP 12, 012.

\bibitem[Wilms et al.(2000)]{WILMS2000} Wilms, J., et al., 2000, ApJ 542, 914.

\bibitem[Zhou et al.(2007)]{ZHOU2007} Zhou, H., et al., 2007, ApJ 658, L13.

\end{thebibliography}
\end{document}